\documentclass[twocolumn,tighten,resetfootnote]{aastex701} %%[linenumbers,trackchanges]
\usepackage{enumitem}
\usepackage{amsmath}
\usepackage[dvipsnames]{xcolor}

\shorttitle{Dusty and Over-pressured}
\shortauthors{Pathak et al.}
\newcommand\edit[1]{{\color{Black}#1}}

\submitjournal{ApJL}
\graphicspath{{./}{}}

\begin{document}

\newcommand\ToDo[1]{\textbf{{\color{Mulberry}#1}}}

\title{Dusty and Over-Pressured: \\ High Radiation Pressures in Young, Massive Star Clusters in NGC 3256}

% Please add your name (and affiliation) here if you would like to join as a co-author! Thank you in advance :)

% -------------------

\author[0000-0003-2721-487X]{Debosmita~Pathak}
\altaffiliation{NSF Graduate Research Fellow}
\affiliation{Department of Astronomy, Ohio State University, 180 W. 18th Ave, Columbus, OH 43210, USA}
\affiliation{Center for Cosmology and Astroparticle Physics, 191 West Woodruff Avenue, Columbus, OH 43210, USA}
\email[show]{pathak.89@osu.edu}
\correspondingauthor{Debosmita~Pathak}

\author[0000-0003-3498-2973]{Lee~Armus}
\affiliation{IPAC, California Institute of Technology, 1200 E. California Blvd, Pasadena, CA 91125, USA}
\email[]{lee@ipac.caltech.edu}

\author[0000-0002-1000-6081]{Sean T. Linden}
\affiliation{School of Physics and Astronomy, Rochester Institute of Technology, 84 Lomb Memorial Drive, Rochester, NY 14623, USA}
\affiliation{Steward Observatory, University of Arizona, 933 N Cherry Avenue, Tucson, AZ 85721, USA}
\email[]{stlsps@rit.edu}

\author[0000-0002-2545-1700]{Adam K. Leroy}
\affiliation{Department of Astronomy, Ohio State University, 180 W. 18th Ave, Columbus, OH 43210, USA}
\affiliation{Center for Cosmology and Astroparticle Physics, 191 West Woodruff Avenue, Columbus, OH 43210, USA}
\email[]{leroy.42@osu.edu}

\author[0000-0003-4023-8657]{Laura~Lenkic}
\affiliation{IPAC, California Institute of Technology, 1200 E. California Blvd, Pasadena, CA 91125, USA}
\email[]{llenkic@ipac.caltech.edu}

\author[0000-0001-8490-6632]{Thomas~Lai}
\affiliation{IPAC, California Institute of Technology, 1200 E. California Blvd, Pasadena, CA 91125, USA}
\email[]{shaoyu@ipac.caltech.edu}

\author[0000-0002-1912-0024]{Vivian U}
\affiliation{IPAC, California Institute of Technology, 1200 E. California Blvd, Pasadena, CA 91125, USA}
\email[]{vivianu@ipac.caltech.edu}

%%%%%%%%%%%%%%%%%%%%%%%%%%%%%%%%%%%%%%%%

\author[0000-0003-0410-4504]{Ashley.~T.~Barnes}
\affiliation{European Southern Observatory, Karl-Schwarzschild-Stra{\ss}e 2, 85748 Garching, Germany}
\email[]{ashley.barnes@eso.org}

\author[0000-0003-3917-6460]{Kirsten~L.~Larson}
\affiliation{AURA for the European Space Agency (ESA), Space Telescope Science Institute, 3700 San Martin Drive, Baltimore, MD 21218, USA}
\email[]{kilarson@stsci.edu}

\author[0000-0002-4378-8534]{Karin M. Sandstrom}
\affiliation{Department of Astronomy \& Astrophysics, University of California, San Diego, 9500 Gilman Dr., La Jolla, CA 92093, USA}
\email[]{kmsandstrom@ucsd.edu}

\author[0000-0002-3139-3041]{Yiqing Song}
\affiliation{European Southern Observatory, Alonso de Córdova, 3107, Vitacura, Santiago, 763-0355, Chile}
\affiliation{Max-Planck-Institut f\"{u}r Radioastronomie, Auf dem H\"{u}gel 69, 53121, Bonn, Germany}
\email[]{ysong@mpifr-bonn.mpg.de}

\author[0000-0003-2377-9574]{Todd A. Thompson}
\affiliation{Department of Astronomy, Ohio State University, 180 W. 18th Ave, Columbus, OH 43210, USA}
\affiliation{Center for Cosmology and Astroparticle Physics, 191 West Woodruff Avenue, Columbus, OH 43210, USA}
\affiliation{Department of Physics, Ohio State University, 91 West Woodruff Ave, Columbus, OH 43210, USA}
\email[]{thompson.1847@osu.edu}

%%%%%%%%%%%%%%%%%%%%%%%%%%%%%%%%%%

\author[0000-0003-0057-8892]{L. Barcos-Muñoz}
\affiliation{National Radio Astronomy Observatory, 520 Edgemont Road, Charlottesville, VA 22903, USA}
\affiliation{Department of Astronomy, University of Virginia, 530 McCormick Road, Charlottesville, VA 22903, USA}
\email{lbarcos@nrao.edu}

\author[0000-0002-4375-254X]{ Thomas Bohn}
\affiliation{Hiroshima Astrophysical Science Center, Hiroshima University, 1-3-1 Kagamiyama, Higashi-Hiroshima, Hiroshima 739-8526, Japan}
\email[]{thomas.bohn@email.ucr.edu}

\author[0000-0002-2688-1956]{V. Charmandaris}
\affiliation{Department of Physics, University of Crete, Heraklion, 71003, Greece}
\affiliation{Institute of Astrophysics, Foundation for Research and Technology-Hellas (FORTH), Heraklion, 70013, Greece}
\affiliation{School of Sciences, European University Cyprus, Diogenes Street, Engomi, 1516, Nicosia, Cyprus}
\email{vassilis@physics.uoc.gr}

\author[0000-0003-0699-6083]{Tanio Díaz-Santos}
\affiliation{Department of Physics, University of Crete, Heraklion, 71003, Greece}
\affiliation{Institute of Astrophysics, Foundation for Research and Technology-Hellas (FORTH), Heraklion, 70013, Greece}
\email[]{tanio@ia.forth.gr}

\author[0000-0003-2638-1334]{Aaron S. Evans}
\affiliation{National Radio Astronomy Observatory, 520 Edgemont Road, Charlottesville, VA 22903, USA}
\affiliation{Department of Astronomy, University of Virginia, 530 McCormick Road, Charlottesville, VA 22903, USA}
\email[]{aevans@virginia.edu}

\author[0009-0002-2049-9470]{Kara N. Green}
\affiliation{Department of Astronomy, University of Virginia, 530 McCormick Road, Charlottesville, VA 22903, USA}
\email{zas6xr@virginia.edu}

\author[0000-0003-4268-0393]{Hanae Inami}
\affiliation{Hiroshima Astrophysical Science Center, Hiroshima University, 1-3-1 Kagamiyama, Higashi-Hiroshima, Hiroshima 739-8526, Japan}
\email{hanae@hiroshima-u.ac.jp}

\author[0000-0001-7690-3976]{Makoto A. Johnstone}
\affiliation{Department of Astronomy, University of Virginia, 530 McCormick Road, Charlottesville, VA 22903, USA}
\email{fhh3kp@virginia.edu}

\author[0000-0003-0532-6213]{Cristina Maria Lofaro}
\affiliation{Department of Physics and Astronomy, University of Kentucky, 505 Rose Street, Lexington, KY 40506, USA}
\email{cristina.lofaro@uky.edu}

\author[0000-0002-1790-3148]{Laura A. Lopez}
\affiliation{Department of Astronomy, Ohio State University, 180 W. 18th Ave, Columbus, OH 43210, USA}
\affiliation{Center for Cosmology and Astroparticle Physics, 191 West Woodruff Avenue, Columbus, OH 43210, USA}
\email[]{lopez.513@osu.edu}

\author[0009-0002-6248-3688]{Jaya Nagarajan-Swenson}
\affiliation{Department of Astronomy, University of Virginia, 530 McCormick Road, Charlottesville, VA 22903, USA}
\affiliation{National Radio Astronomy Observatory, 520 Edgemont Road, Charlottesville, VA 22903, USA}
\email{jaya@virginia.edu}

\author[0000-0001-5231-2645]{Claudio Ricci}
\affiliation{Department of Astronomy, University of Geneva, ch. d'Ecogia 16, 1290, Versoix, Switzerland}
\affiliation{Instituto de Estudios Astrof\'{\i}sicos, Facultad de Ingenier\'{\i}a y Ciencias, Universidad Diego Portales, Avenida Ejercito Libertador 441, Santiago, Chile}
\affiliation{Kavli Institute for Astronomy and Astrophysics, Peking University, Beijing 100871, China}
\email[]{claudio.ricci.astro@gmail.com}

\author[0000-0003-4286-4475]{María Sánchez-García}
\affiliation{Department of Physics, University of Crete, Heraklion, 71003, Greece}
\affiliation{Institute of Astrophysics, Foundation for Research and Technology-Hellas (FORTH), Heraklion, 70013, Greece}
\email[]{msanchez@ia.forth.gr}

\author[0000-0003-0378-4667]{Jiayi~Sun}
\affiliation{Department of Physics and Astronomy, University of Kentucky, 505 Rose Street, Lexington, KY 40506, USA}
\email{jysun.princeton@gmail.com}

\author[0000-0003-3638-8943]{N. Torres-Alb\`{a}}
\altaffiliation{GECO Fellow}
\affiliation{Department of Physics and Astronomy, Clemson University, Kinard Lab of Physics, Clemson, SC 29634, USA}
\affiliation{Department of Astronomy, University of Virginia, P.O. Box 400325, Charlottesville, VA 22904, USA}
\email{ntorresalba@gmail.com}

\author[0000-0001-5434-5942]{Paul P.~van der Werf}
\affiliation{Leiden Observatory, Leiden University, PO Box 9513, 2300~RA Leiden, The Netherlands}
\email{pvdwerf@strw.leidenuniv.nl}

% ----- Please add your name + orcID + affiliation + EMAIL! ----- %

% !! NOTE: PLEASE REMEMBER TO ADD YOUR EMAIL !! The overleaf pdf won't compile without an email for each author :(

% \collaboration{all}{GOALS Collaboration}


\begin{abstract}

Stellar feedback (e.g., radiation, stellar winds, photo-ionization, supernovae) sets \edit{star formation} efficiencies, drives cloud dispersal, shapes cluster evolution, and is highly dependent on the local environment. We present the first cluster-scale measurements of all major modes of pre-supernova stellar feedback \edit{in $\sim$1300 young, massive star clusters in NGC~3256, the closest merging luminous infrared galaxy (LIRG)}. Using a combination of \edit{VLT/MUSE, HST, JWST/NIRCam, JWST/MIRI, and ALMA} data, we measure the strength of stellar feedback (\edit{ultraviolet, infrared}, ionizing radiation pressures, ionized gas pressure, stellar wind pressure) across NGC~3256, \edit{and compare to feedback measurements in normal star forming galaxies from the PHANGS sample. While ionized gas pressure is the dominant feedback mechanism in normal galaxies, radiation pressure dominates over ionized gas pressure in NGC~3256} (accounting for $\gtrsim50\%$ of the total pre-supernova feedback budget). \edit{Despite $\sim100\times$ higher local interstellar medium (ISM) pressures in NGC~3256 compared to PHANGS,} most star clusters in NGC~3256 still appear over-pressured by about a factor of three relative to the confining ISM pressures, suggesting that pre-supernova feedback is critical for driving \ion{H}{2} region expansion \edit{even} in dense starburst environments. Only clusters in the densest regions (within $\sim1$~kpc of either nucleus and along the overlap region, $\Sigma_{\rm Mol}\gtrsim500\,M_\odot\rm\,pc^{-2}$) appear confined by the dense ISM.  
\end{abstract}

\keywords{\uat{Luminous infrared galaxies}{946} --- \uat{Stellar feedback}{1602} --- \uat{Star forming regions}{1565} --- \uat{Interstellar medium}{847} --- \uat{Extragalactic astronomy}{506}}

\section{Introduction} \label{sec:introduction}
 
Feedback from young, massive stars regulates the evolution of the interstellar medium (ISM) by injecting radiation, momentum, and mechanical energy into their local environments. This feedback regulates the duration and efficiency of \edit{star formation} by ionizing and dispersing \edit{star forming} gas from the scales of individual \edit{star forming} regions to \edit{kiloparsec scales} \citep[see e.g., recent reviews by][]{Klessen2016,Chevance2020a,Schinnerer2024}.              

In particular, pre-supernova stellar feedback plays an important role in shaping the local ISM around young clusters before the first supernovae commence \citep[e.g.,][]{Lopez2011, Lopez2014, Barnes2020, Olivier2021, DellaBruna2022, Pedrini2024, Pathak2025a, Pathak2025b}.
How a \edit{star forming} region evolves before the onset of supernovae depends on which early feedback mechanisms (such as radiation pressure, warm gas pressure, stellar winds) dominate, and the relative importance of different mechanisms may vary by environment.
Models suggest that pre-supernova feedback, particularly \edit{infrared (IR)} radiation pressure, may be important in \edit{luminous infrared galaxies (LIRGs)} and a critical component of the large-scale outflows seen in many of these galaxies \citep{Thompson2005, 2005MURRAY, Murray2010, 2011Hopkins, Krumholz2012, Krumholz2013, Krumholz2019, Murphy2022, Menon2023}.
In addition to the relative impact of different feedback mechanisms, whether pre-supernova stellar feedback can efficiently clear natal gas depends on the balance between total feedback and the confining pressure of the surrounding ISM \citep[][]{Barnes2021, Pathak2025b}. 
Hence, a careful accounting of the total pre-supernova feedback output from young clusters, including all major modes of radiation pressure, ionized gas, and stellar winds in the context of their local environment is necessary to constrain the impact of stellar feedback on the dynamical evolution of \edit{star forming} regions and phase-balance in the ISM.

In the local Universe, primarily in dusty galaxy centers including the central molecular zone (CMZ) of the Milky Way, high dust column densities (especially in the earliest stages of \edit{star formation} and photo-ionization) can lead to radiation pressure driving the dynamics of \edit{star forming} regions \citep[][]{Krumholz2019}. 
In the same environments, high gas and stellar mass densities, and high turbulent gas pressures can confine young \edit{star forming} regions despite intense stellar feedback \citep{Barnes2020,Krieger2020,Barnes2021,McLeod2021,Barnes2026}. Analogous environments are expected to be widespread in extreme starbursts and cosmic noon galaxies \citep{Kruijssen2013,Swinbank2011}, where the average dust column density is high, the ISM is highly turbulent and pressurized, and \edit{star formation} activity is more clumpy and intense. In these distant systems, however, it is impossible to resolve the \edit{star forming} gas and young stellar populations on the $\sim10$ pc scales required to measure cluster-scale properties, feedback yields, and ISM conditions. Local ($z\lesssim0.1$) \edit{LIRGs (galaxy-integrated total infrared luminosity} $L_{\rm TIR}>10^{11}L_\odot$) and ultra-luminous infrared galaxies (ULIRGs; $L_{\rm TIR}>10^{12}L_\odot$) provide the best local laboratories for constraining the dominant mode of stellar feedback, and for testing whether the enhanced stellar feedback from intense \edit{star formation} can overcome the correspondingly elevated confining pressure of the dense ISM.

In this Letter, we present the first resolved measurements of all major modes of pre-supernova stellar feedback and confining ISM pressures for $\sim$1300 star clusters in NGC~3256 ($L_{\rm TIR} = 3.6 \times 10^{11} \rm \, L_\odot$), a gas-rich late-stage merger starburst at $D=37.4$ Mpc
with multi-wavelength coverage from \edit{VLT/MUSE, HST, JWST, and ALMA}, obtained as part of the Great Observatories All-sky LIRG/ULIRG Survey \citep[GOALS;][]{Armus2009}. 
NGC~3256 hosts widespread dust-obscured \edit{star formation} and a rich population of young, massive clusters \citep{Goddard2010, Mulia2016, Linden2017, Adamo2020, Linden2021, Linden2024}. It is the most luminous system at $z<0.01$, and since it is nearby, combines extreme gas-rich and dusty conditions with the high spatial resolution required to connect feedback from young clusters to their local environments.

\begin{figure*}[ht]
\centering
\includegraphics[width=1\textwidth]{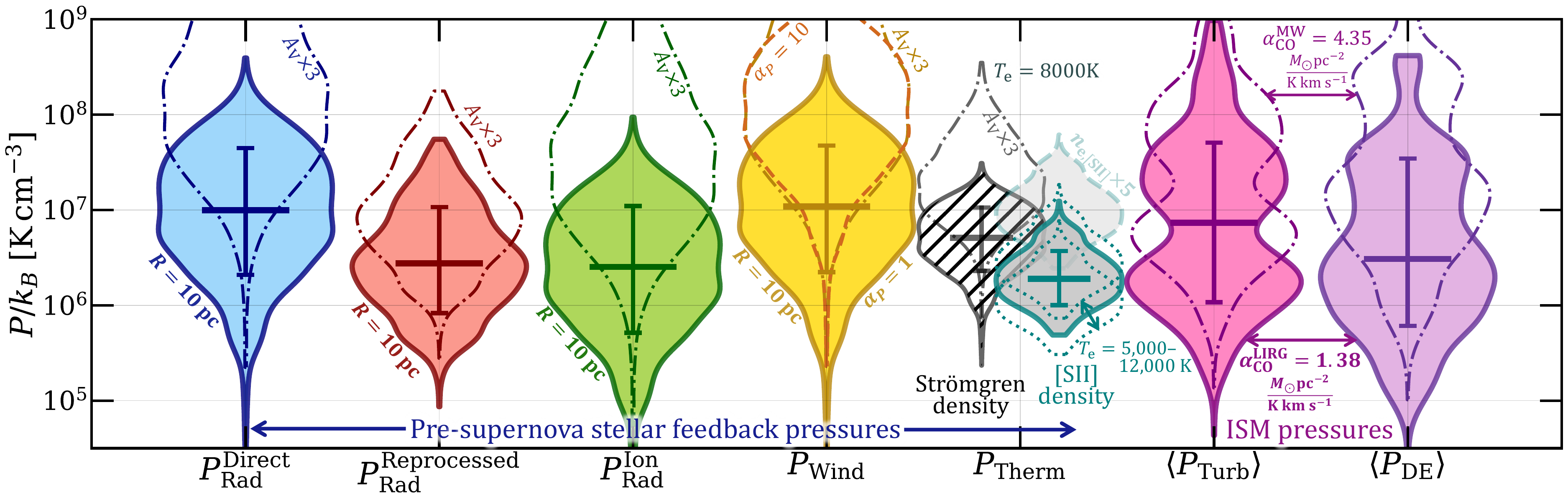} \\
\vspace{-1.00mm} 
\includegraphics[width=1\textwidth]{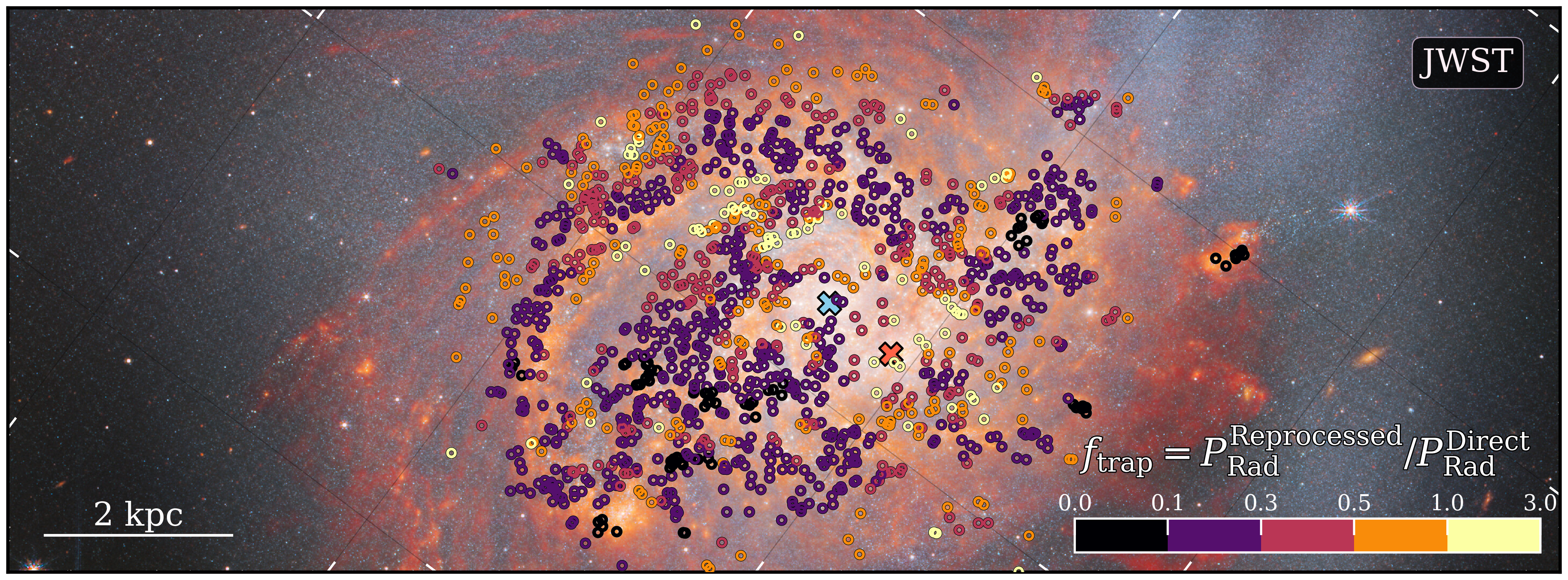} \\
\vspace{-1.00mm} 
\includegraphics[width=1\textwidth]{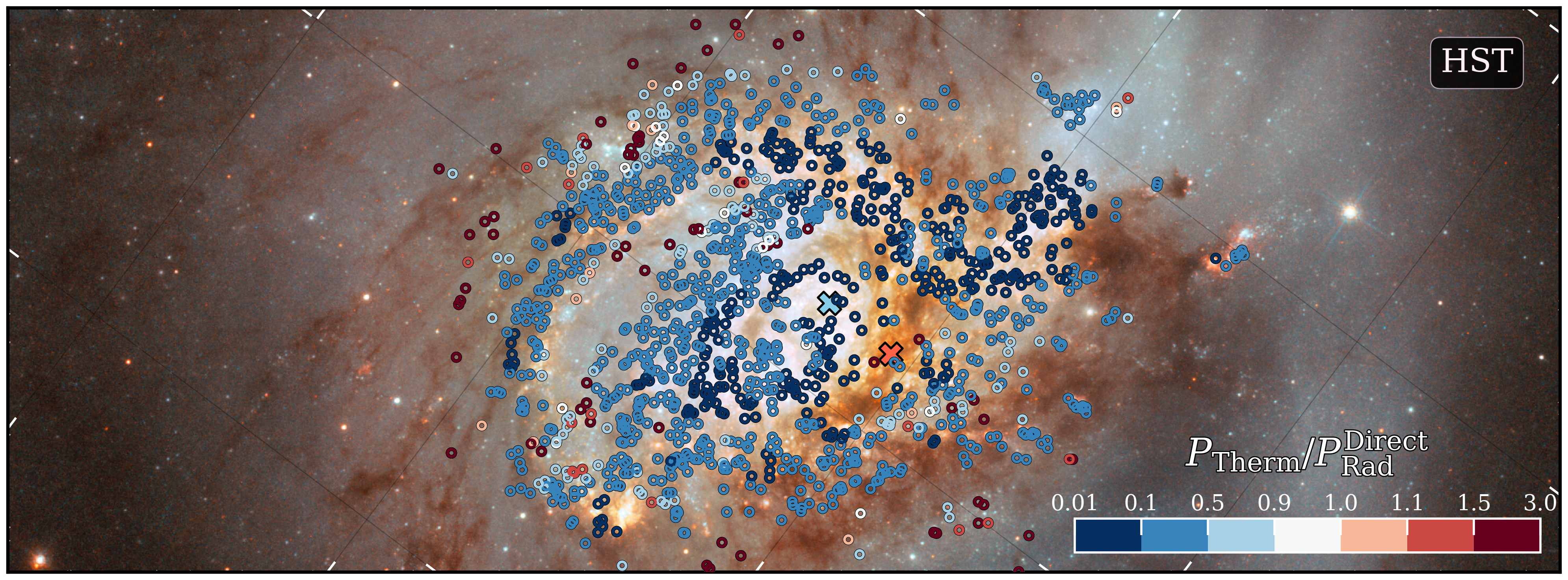} 
\caption{
\textbf{Top}: Summarizing the median, $16^{\rm th}{-}84^{\rm th}$ percentile, and distribution of stellar feedback and ambient ISM pressures: UV radiation pressure on dust ($P_{\rm Rad}^{\rm Direct}$; blue), IR radiation pressure on dust ($P_{\rm Rad}^{\rm Reprocessed}$; red), ionizing radiation pressure on H ($P_{\rm Rad}^{\rm Ion}$; green), stellar wind pressure ($P_{\rm Wind}$; yellow), warm ionized gas pressure ($P_{\rm Therm}$; gray \edit{and teal}), turbulent ISM pressure ($\langle P_{\rm Turb}\rangle$; pink) and ISM disk equilibrium pressure ($\langle P_{\rm DE}\rangle$; purple). Dot-dashed lines show respective pressure distributions at $A_{\rm V}\times 3$. \edit{Orange dashed lines indicate $P_{\rm Wind}$ for $\alpha_P=10$. We include $P_{\rm Therm}$ values using $n_{\rm e}$ from the Strömgren estimate (grey) and [SII] (teal), at fiducial $T_{\rm e}=8000\rm\,K$. Dotted lines vary $T_{\rm e}$ between 5,000 K and 12,000 K, and dashed lines show $n_{\rm e, [SII]}\times 5$.} Pink and purple dot-dashed lines use a Milky Way $\alpha_{\rm CO}^{\rm MW}$ instead of the fiducial $\alpha_{\rm CO}^{\rm LIRG}=1.38 \rm \, M_\odot pc^{-2} / (K \, km \, s^{-1})$. 
\textbf{Middle}: JWST RGB image of NGC 3256, with locations of the Northern (blue X) and Southern (red X) nucleus, with \citet{Linden2024} clusters overlaid, colored by $f_{\rm trap}=P_{\rm Rad}^{\rm Reprocessed}/P_{\rm Rad}^{\rm Direct}$. 
\textbf{Bottom}: HST image with clusters colored by $P_{\rm Rad}^{\rm Direct} / P_{\rm Therm}$.
$P_{\rm Rad}^{\rm Direct}$ is the dominant stellar feedback term in most star clusters.
}
\label{fig:ngc3256-intro-all-pressures}
\end{figure*}

\section{Estimating Cluster-scale Feedback \& ISM Pressures}
\label{sec:data-and-meth}

\subsection{Cluster Sample} \label{sec:cluster-sample}

Our cluster sample is drawn from the JWST/NIRCam catalog presented in detail in \citet{Linden2024}. Briefly, star cluster candidates were selected as having a local S/N of $\geq3$ in two or more contiguous pixels in NIRCam F150W, F200W, and F335M filters\footnote{F150W and F200W are the filters least affected by potential contributions from either a hot dust component or circumstellar dust from AGB stars, which can have a significant affect on the integrated flux of star clusters at $\lambda \geq 4 \mu$m \citep{Conroy2016}. On the other hand, our clusters show brighter F335M emission than the modeled SSPs \citep[][]{Linden2024}, indicating that F335M shows significant contribution from PAHs in our cluster sample.} using the Source Extractor software package \citep{SEP}, resulting in a candidate list of 4984 sources that are detected across all three filters. Two dimensional Gaussian profiles are then fit to all candidates to measure the major- and minor-axis FWHM at F150W and F200W. In order to identify compact sources we require the fitted major-axis FWHM to be $< 2\times$ the FWHM of the F150W and F200W instrumental point-spread functions (0.05"$= 10$ pc at the distance of NGC~3256). This requirement removes 1923 candidates, including 161 objects identified by-eye as either background galaxies or foreground stars.
\edit{We retain the 1722 sources with corresponding 3 sigma detections in existing HST F336W, F435W, and F814W images.}
% We retain all 1722 sources with corresponding detections in existing HST optical cluster catalogs of NGC 3256 \citep[][]{Linden2021}. 
Finally, in this study, we restrict our analysis to the 1335 young, compact massive star clusters (1) without extended nebular emission, (2) with joint JWST/MIRI and NIRCam (ERS 1328), HST (GO 10592, GO 11196, GO 13333, and GO 15472), VLT/MUSE, and ALMA coverage (12m+7m+TP $\rm CO(2{-}1)$, 2015.1.00714.S; K. Sliwa) at S/N$>3$ at cluster locations, (3) with compact $\rm H\alpha$ emission (MUSE), and (4) robust [SII]-based electron number-density measurements. 
The requirement of $\rm H\alpha$ detections means that our sample excludes the very youngest embedded clusters, and enables direct comparison with nearby galaxies \citep[here, primarily][]{Groves2023, Barnes2026}.

Following previous feedback pressure studies in the Milky Way and nearby galaxies, we estimate the effective pressure from each pre-supernova feedback channel assuming a spherical shell of radius $R$ \citep[e.g.,][]{Lopez2014, Barnes2022, Pathak2025a, Pathak2025b}. Since each cluster in \citet{Linden2024} is confirmed to be a point source in two starlight (F150W, F200W) and one PAH filter (F335M), this sets an upper bound on cluster sizes as $8.4\rm\,pc$ at the distance of NGC~3256. We assume a conservative fiducial value of $R=10\rm\,pc$ where relevant, \edit{which sets a lower bound on pressures}. 
We correct all relevant optical line fluxes ($\rm H\alpha$, [SII]) using the Balmer decrement $A_{\rm V}$ and the \citet{Gordon2023} extinction curve at Milky Way $R_{\rm V}=3.1$. We perform local background-subtraction for all intensities using the median pixel intensity (after $2\sigma$ outlier rejection) between $2{-}3\arcsec$ around $0\farcs8$ apertures at each cluster location. Since our lowest resolution dataset is MUSE at $0\farcs8$, we convolve all images to $0\farcs8$ and repeat aperture photometry to confirm that the integrated flux agrees to within 15\% between the native and $0\farcs8$ resolution images.

\edit{Finally, we adopt a spherical shell model to estimate the net pressure exerted by radiation, stellar winds, and thermal expansion of ionized gas. While this provides a useful first-order approximation,
% on median across large samples, 
it does not capture the anisotropic expansion expected in a turbulent, inhomogeneous ISM. 
Both observations and simulations show that feedback preferentially propagates into low-density regions, encounters greater resistance in denser environments, and can provide additional pressure-support through turbulent mixing, producing spatially non-uniform pressure distributions 
\citep[e.g.,][]{2007MacLow, Rogers2013, Geen2021, Lancaster2026}.
For example, X-ray observations indicate that hot gas may escape through low-density channels \citep[e.g.,][]{Lopez2011, Rosen2014, Rodriguez2026}.
Additionally, momentum-driven feedback will accelerate low column density sightlines preferentially \citep{2016Thompson}. 
% shell fragmentation can further create low-density channels through which hot gas, stellar winds, and radiation can escape, reducing their effective momentum coupling to the surrounding ISM \citep[][]{Krumholz2012, Krumholz2013}. 
% Hence, the spherical shell model may overestimate the actual feedback pressure in individual regions where shells fragment and open such low-density channels, while suppressing local pressure variations in non-spherical shells during inhomogeneous expansion.
Thus, the spherical approximation
% Our results should thus be interpreted as characteristic of the median behavior of the cluster population, but 
may not accurately describe the full dynamics of individual regions.}

\subsection{Pre-Supernova Feedback Pressures} \label{sec:measuring-pre-supernova-feedback-pressures}

We estimate the contribution from pre-supernova stellar feedback mechanisms as summarized below \citep[following the methods in][]{Barnes2022, Pathak2025a, Pathak2025b}.

\subsubsection{Radiation Pressures} 

We measure radiative feedback as in \citet{Pathak2025a}. This includes the direct radiation pressure from \edit{ultraviolet (UV)} photons (starlight) on dust grains, 
\begin{equation}
\begin{split} 
P_{\rm Rad}^{\rm Direct} 
    &= \bigl (1-e^{-\langle \tau_{\rm UV} \rangle} \bigr ) \dfrac{ L_{\rm bol}}{4 \pi R^2 c},
    \label{eq:P-Rad-Direct}
\end{split} 
\end{equation}
where \edit{$c$ is the speed of light,} $L_{\rm bol} = 88 L_{\rm H\alpha}^{\rm corr}$ is the bolometric luminosity of the cluster assuming a single stellar population (SSP) of age $<4$ Myr using \textsc{Starburst99} \citep[][model parameters as in \citealp{Pathak2025a}]{Leitherer1999}, using the local background-subtracted MUSE Balmer decrement extinction-corrected H$\alpha$ luminosity $L_{\rm H\alpha}^{\rm corr}$ for each cluster (J. Nagarajan-Swenson et al. submitted). 
For consistency, we check that the MUSE background-subtracted $L_{\rm H\alpha}$ at a spatial resolution of $0\farcs8$ (FWHM) shows very good agreement with native resolution ($0\farcs1$) HST $L_{\rm H\alpha}$ \citep[continuum-subtracted;][]{Larson2023} background-subtracted using the same $2\arcsec{-}3\arcsec$ apertures. In fact, HST $L_{\rm H\alpha}$ shows a systematic 0.1 dex positive offset from MUSE $L_{\rm H\alpha}$. Given the good consistency between HST and MUSE, we prefer the MUSE H$\alpha$ maps due to higher sensitivity and lower noise, allowing for better detection and more stable background determination in more diffuse environments.

We estimate the radiation pressure-mean effective UV optical depth \citep[see \S3.2 in][]{Pathak2025a},
\begin{equation}
\begin{split} 
    \langle \tau_{\rm UV} \rangle = 0.78 \tau_{\rm 150\,nm} \approx 2.54  A_{\rm H\alpha}.
\end{split} 
\end{equation}
We similarly estimate the reprocessed radiation pressure from IR photons on grains,
\begin{equation}
\begin{split} 
P_{\rm Rad}^{\rm Reprocessed} 
    &= f_{\rm MIRI}^{\rm TIR} \sum_{\rm MIRI}\bigl (1-e^{-\tau_{\rm MIRI}} \bigr ) \dfrac{ L_{\rm MIRI}}{4 \pi R^2 c},
    \label{eq:P-Rad-Direct}
\end{split} 
\end{equation}
where we use $f_{\rm MIRI}^{\rm TIR}=5$ as the fiducial value, since MIRI $\rm F560W + F770W + F1500W$ capture $1/5^{\rm th} {-} 1/6^{\rm th}$ of the total IR radiation pressure over a realistic range of radiation field intensities for nebular regions $U = 10^2 {-} 10^5$ \citep[][]{DiazSantos2017}, using the \citet[][]{Hensley2023} dust models.\footnote{See Appendix B in \citet[][]{Pathak2025a} for full details on estimating $f_{\rm MIRI}^{\rm TIR}$ using different combinations of MIRI filters and \citet[][]{Hensley2023} dust SEDs.} $L_{\rm MIRI}$ and $\tau_{\rm MIRI}$ are the luminosity and effective optical depth for each MIRI filter \citep[as in][]{Pathak2025a}. 

Finally, we include the pressure from ionizing radiation as,
\begin{equation}
\begin{split} 
P_{\rm Rad}^{\rm Ion} 
    &= \dfrac{ L_{\rm Ion}^{\rm abs}}{4 \pi R^2 c} = \dfrac{h \langle \nu_{\rm Ion}\rangle L_{\rm H \alpha}^{\rm corr}}{0.45 h \nu_{\rm H \alpha} \times 4 \pi R^2 c} \approx \dfrac{ 21 L_{\rm H\alpha}^{\rm corr}}{4 \pi R^2 c},
    \label{eq:P-Rad-Ion}
\end{split} 
\end{equation}
where $h\langle \nu_{\rm Ion}\rangle \approx 18 \rm \, eV$ and 
\edit{$h\nu_{\rm H \alpha} = (1/2^2 - 1/3^2)\times13.6 \rm\, eV = 1.89 \, eV$} are the mean energy of an ionizing photon and the energy of an H$\alpha$ photon respectively \citep[as in][]{Barnes2022, Pathak2025a}.

In Fig.~\ref{fig:ngc3256-intro-all-pressures} we summarize the distribution of pre-supernova feedback pressures for our cluster sample. 
% Cluster-scale pressures span several orders of magnitude across our sample, and on median,
% the dusty starburst environments of 
On median, clusters in NGC~3256 show high radiation pressures, with $P_{\rm Rad}^{\rm Direct}/k_B \approx 10^{7} \, \rm K \, cm^{-3}$, and $P_{\rm Rad}^{\rm Reprocessed} \approx P_{\rm Rad}^{\rm Ion} \approx 0.3 P_{\rm Rad}^{\rm Direct}$. 

Notably, our fiducial radiation pressure estimates are likely lower limits on the actual cluster-scale radiation pressures. The scales at which radiation pressure acts is likely smaller than the conservative $R=10$ pc assumption since our regions are unresolved, where smaller sizes would yield higher radiation pressures ($R=5$ pc as dashed contours in Fig.~\ref{fig:ngc3256-intro-all-pressures}).

The MUSE Balmer decrement $A_{\rm V}$ may also be an underestimate of the true attenuation in clusters, since our $A_{\rm V}$ measurement is diluted by averaging the cluster with the diffuse gas along the line-of-sight, and surrounding gas at $0\farcs8$ scales.
If the true $A_{\rm V}$ is higher than what we estimate, then the true luminosity of the region will also be higher, and so will the UV optical depth (although this is a second-order effect).
We include for example the effect of increasing $A_{\rm V}$ by a factor of 3 in Fig.~\ref{fig:ngc3256-intro-all-pressures} (dot-dashed lines).

\subsubsection{Mechanical Pressure from Stellar Winds}

We estimate the mechanical pressure from a momentum-conserving stellar wind \citep[following][]{Rosen2014, Barnes2021, Lancaster2021a},
\begin{equation}
\begin{split} 
P_{\rm Wind} &= \dfrac{\alpha_P \dot{P}_{\rm Wind}}{4 \pi R^2} =  \dfrac{\alpha_P\sqrt{2 \dot{M}_{\rm Wind} L_{\rm mech}}}{4\pi R^2 },
\end{split} 
\end{equation}
by scaling the luminosity-weighted \textsc{Starburst99} mechanical luminosity $L_{\rm mech}$ and mass-loss rate $\dot{M}_{\rm Wind}$ averaged over the first 4 Myr of SSP evolution \citep[as in][]{Pathak2025b}, and a fiducial momentum coupling efficiency of $\alpha_P = 1$ \citep[as in][]{Lancaster2021a}. However, $\alpha_P$ is highly uncertain, with estimates ranging from order unity \edit{for a momentum-conserving wind} \citep[][]{Lancaster2025a, Lancaster2025b}, up to $\sim 10$ \edit{for energy conservation} \citep{Lancaster2026}, and depends on ISM density and porosity \citep[][]{Dale2017, Kruijssen2018}. 
This results in median fiducial $P_{\rm Wind} / k_B \approx 10^{6.5} \, \rm K \, cm^{-3}$ \edit{for $\alpha_P=1$, and we show how $P_{\rm Wind}$ varies between momentum and energy conservation ($\alpha_P = 1{-}10$) in} Fig.~\ref{fig:ngc3256-intro-all-pressures}.
\edit{This suggests a large (one order of magnitude) uncertainty in $P_{\rm Wind}$, making this our most uncertain pressure term. While $\alpha_P = 1{-}10$ places conservative lower and upper bounds on $P_{\rm Wind}$,}
lacking independent empirical constraints on $P_{\rm Wind}$, we only include $P_{\rm Wind}$ \edit{at $\alpha_P=1$ (momentum conserving wind)} for completeness, \edit{which is consistent with how $P_{\rm Wind}$ is estimated in previous literature \citep[e.g.,][]{Lopez2014, Barnes2020, Barnes2022}}.

\subsubsection{Warm Gas Pressure}

The thermal pressure from ionized nebular gas assuming fully ionized H and singly ionized He is given by,
\begin{equation}
\begin{split} 
P_{\rm Therm} &= 2 n_{\rm e, [SII]} k_B T_{\rm e},
\end{split} 
\end{equation}
where $n_{\rm e, [SII]}$ is the electron number density estimated from the MUSE [SII] line ratio using \textsc{Pyneb} \citep[][]{Luridiana2015}, and we assume a fixed $T_{\rm e}=8000 \rm \, K$, which yield median $P_{\rm Therm} / k_B \approx 10^{6.3} \rm\,K\,cm^{-3}$, with smaller scatter than other pressure terms.
Fig.~\ref{fig:ngc3256-intro-all-pressures} includes the resulting variation in $P_{\rm Therm}$ by varying $T_{\rm e}$ from 5,000${-}$1,2000\,K, and increasing $n_{\rm e, [SII]}$ by a factor of 5. Note that we exclude regions which enter either the low or high density limit for [SII]. 

We also include the Str\"omgren estimate,
\begin{equation}
    P_{\rm Therm, Str\ddot{o}m} = 2 \sqrt{\dfrac{3 Q_0}{4\pi R^3 \alpha_B}} \, k_B T_{\rm e},
\end{equation}
which yields median $P_{\rm Therm, Str\ddot{o}m}/k_B\approx 10^{6.5} \rm\,K\,cm^{-3}$, $0.2{-}0.3$ dex higher than $P_{\rm Therm}$ (Fig.~\ref{fig:ngc3256-intro-all-pressures}) with similar scatter. 
While $n_{\rm e, [SII]}$ is the more reliable estimate of the physical density of the [SII] emitting gas, it may be biased due to dilution with diffuse ionized gas in the foreground and gas in the $0\farcs8$ MUSE beam. $n_{\rm e, Str\ddot{o}m}$, on the other hand, yields a volume-averaged density, and does not account for the volume filling factor or clumpiness of the ionized gas. 
The real $P_{\rm Therm}$ is thus uncertain by $0.2{-}0.3$ dex, we include both estimates for completeness (Fig.~\ref{fig:ngc3256-intro-all-pressures}), and use $n_{\rm e, [SII]}$ as our fiducial estimate.

\medskip 

Adding up the contribution from these different pre-supernova feedback modes, we define the total internal feedback pressure in each cluster as
\begin{equation}
P_{\rm Feedback}^{\rm tot}
= P_{\rm Rad}^{\rm Direct}
+P_{\rm Rad}^{\rm Reprocessed}
+P_{\rm Rad}^{\rm Ion}
+P_{\rm Wind}
+ P_{\rm Therm}.
\label{eq:pfeedback-total-main}
\end{equation}
While the individual momentum contributions from different feedback channels may act on slightly different spatial scales or interact non-linearly \citep{Teh2026}, Eq.~\ref{eq:pfeedback-total-main} is the best current estimate of the net outward pressure acting on a single shell for extragalactic clusters we cannot fully resolve.

\subsection{Ambient ISM Pressures} \label{sec:measuring-ism-pressures}

We contextualize the strength of pre-supernova feedback pressures against the ambient ISM pressure around the clusters. 
We use cold molecular gas to measure the ambient ISM pressure as the mass-weighted median pressure within $3\arcsec$ of each cluster. The mass-weighting preferentially returns the ISM pressure characteristic of local giant molecular clouds \citep[see][]{Sun2022, Sun2023, Pathak2025b}.\footnote{Our mass-weighted median measurements are robust to within $20\%$ when varying aperture sizes from $2\arcsec {-} 6\arcsec$. Beyond $\sim 10\arcsec$ aperture sizes, medians trend towards the disk average and no longer capture local variation.} 
We include the two common methods of estimating the ISM pressures in $3\arcsec$ apertures around clusters.  %following \citet[][]{Sun2020, Sun2022, Sun2023}.

Using $0\farcs8$ resolution ALMA $\rm CO(2{-}1)$ intensity and velocity maps, we estimate the turbulent gas pressure \citep[as in][]{Sun2020},
\begin{equation}
    P_{\rm Turb} = \rho_{\rm Mol} \sigma_{\rm Mol}^2 = \dfrac{\Sigma_{\rm Mol} A_{\rm beam}}{\frac{4}{3}\pi \bigl (\frac{D_{\rm beam}}{2} \bigr )^3}\sigma_{\rm CO(2{-}1)}^2, \label{eq:p-turb}
\end{equation}
where $A_{\rm beam}$ and $D_{\rm beam}$ are the beam area and diameter respectively for the $\rm CO(2{-}1)$ image, $\sigma_{\rm Mol} = \sigma_{\rm CO(2{-}1)}$ is the $\rm CO(2{-}1)$ velocity dispersion corrected for the imaging channel width of $2.5 \rm \, km \, s^{-1}$, and $\Sigma_{\rm Mol}$ is the molecular gas surface density \citep[processed using the PHANGS-ALMA pipeline to match][]{Sun2023}. 
We use $R_{2{-}1}=0.8$ \citep{1995Aalto}, and a CO-to-$\rm H_2$ conversion factor of $\alpha_{\rm CO}^{\rm LIRG} = 1.38 \, M_\odot \rm pc^{-2} / (K \, km \, s^{-1})$ \citep[from][]{Brunetti2024}.
This is lower than the Milky Way average, and in Fig.~\ref{fig:ngc3256-intro-all-pressures} we include how $\langle P_{\rm Turb} \rangle$ and $\langle P_{\rm DE} \rangle$ change if we assume $\alpha_{\rm CO}^{\rm MW} = 4.35 \, M_\odot \rm pc^{-2} / (K \, km \, s^{-1})$.
This yields $P_{\rm Turb}$ estimates consistent with \citet{Brunetti2021}, the main difference being that we perform inclination correction as $i=20^\circ$ and $i=60^\circ$ in the Northern and Southern companion, respectively \citep[see][]{Sakamoto2014}.
This corrects $\Sigma_{\rm Mol}$ and $\sigma_{\rm Mol}$ for line-of-sight projection effects by a factor of $\cos i$ and $\sqrt{\cos i}$ respectively.
While the CO line profiles are generally consistent with a single Gaussian around our clusters \citep{Brunetti2024}, future work will present line profile decompositions. This may in turn result in lower ISM pressures, and we use the current (higher) ISM pressures \citep[consistent with][]{Brunetti2021} as our fiducial estimate.
% Fig.~\ref{fig:external-ism-pressures} includes the mass-weighted $\langle P_{\rm Turb} \rangle$ around each cluster. 
The Northern and Southern galaxy show different molecular gas densities, which result in a bimodal distribution.

We also estimate the disk dynamical equilibrium pressure \citep[as in][]{Ostriker2010, Sun2022, Ostriker2022},
\begin{equation}
\begin{split} 
    P_{\rm DE} &= \dfrac{\pi}{2} G \Sigma_{\rm Gas}^2 + \Sigma_{\rm Gas} \sigma_{\rm Gas} \sqrt{2 G \rho_*} \\
    &\approx \dfrac{\pi}{2} G \Sigma_{\rm Mol}^2 + \Sigma_{\rm Mol} \sigma_{\rm CO(2{-}1)} \sqrt{2 G \rho_*}, \label{eq:PDE}
\end{split} 
\end{equation}
and the mass-weighted median $\langle P_{\rm DE} \rangle$, since molecular gas dominates the total gas mass in LIRGs.
We estimate $\rho_*$ directly from NIRCam F200W intensities assuming $M_*/L=0.5$, following \citet[][]{Pathak2025a}.

We use $\langle P_{\rm Turb} \rangle$ as the effective confining ISM pressure, and note that several underlying assumptions for Eq.~\ref{eq:PDE} for estimating $P_{\rm DE}$ are likely not valid for NGC~3256: (1) the gas likely has not settled in an equilibrium state, so $P_{\rm DE}$ may not correspond to the physical confining pressure in the ISM; (2) an undisturbed disk geometry may not hold for both the gas and stellar distribution in a late stage merger; and (3) the $M_*/L$ is highly uncertain, and may lead to an underestimate of $\rho_*$, and hence $P_{\rm DE}$.

\section{Results} \label{sec:results}

\begin{figure*}[ht]
\centering
\includegraphics[width=1\textwidth]{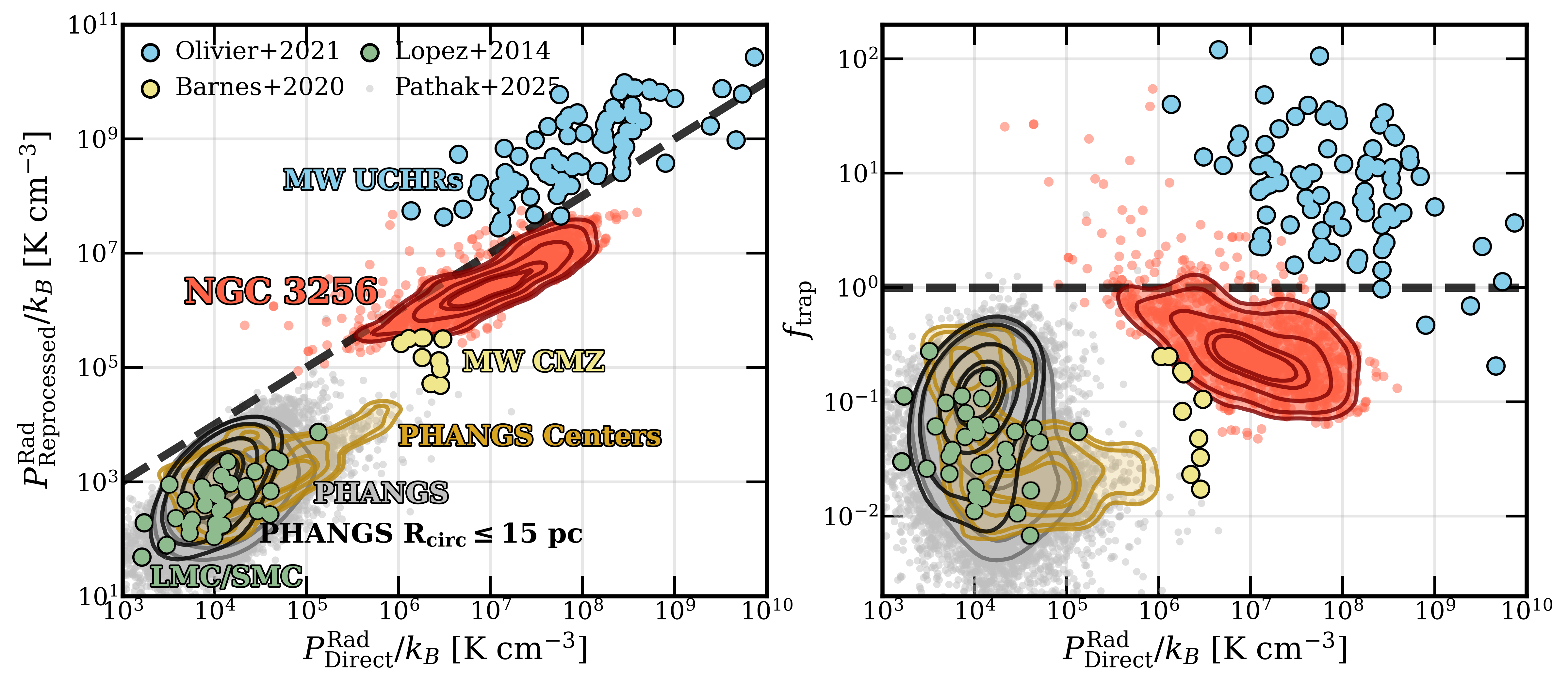} \\
\vspace{-1.00mm} 
\includegraphics[width=1\textwidth]{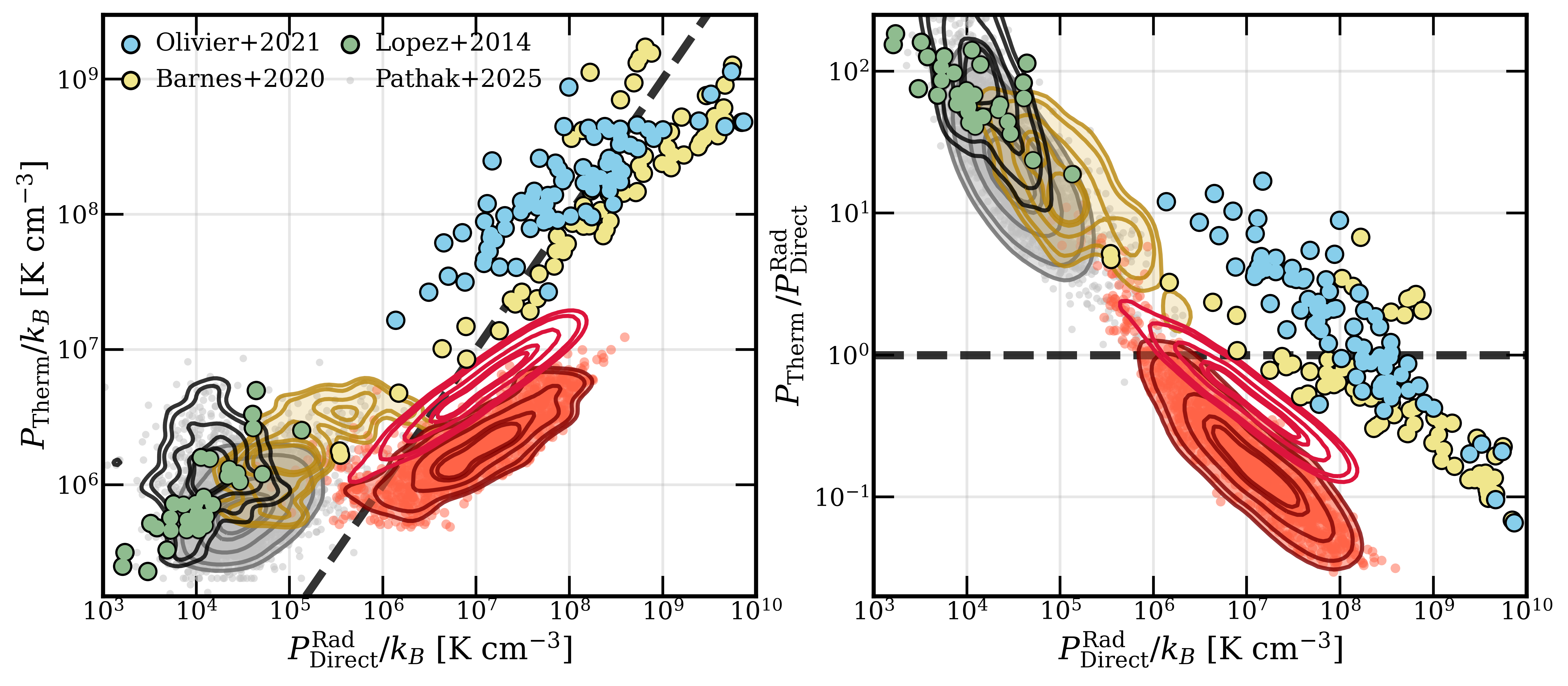}
\caption{
\textbf{Top}: Comparing UV and IR radiation pressures on dust, $P_{\rm Rad}^{\rm Direct}$ and $P_{\rm Rad}^{\rm Reprocessed}$ (top left), for clusters in NGC~3256 (red; this work), \ion{H}{2} regions in PHANGS galaxies \citep[grey points and contours;][]{Pathak2025b, Pathak2025a}, sub-sample of PHANGS \ion{H}{2} regions in galaxy centers (brown contours) and with similar sizes ($R\leq15$ pc; black contours), Magellanic Cloud \ion{H}{2} regions \citep[green points;][]{Lopez2014}, \ion{H}{2} regions in the Milky Way CMZ \citep[yellow points;][]{Barnes2020}, and ultra-compact \ion{H}{2} regions (UCHRs) in the Milky Way \citep[blue points;][]{Olivier2021}. The dashed line marks $P_{\rm Rad}^{\rm Reprocessed} = P_{\rm Rad}^{\rm Direct}$. The top right panel similarly compares the IR-to-UV radiation pressure ratio $f_{\rm trap} = P_{\rm Rad}^{\rm Reprocessed} / P_{\rm Rad}^{\rm Direct}$ across samples.
\textbf{Bottom}: Comparing $P_{\rm Rad}^{\rm Direct}$ and the warm gas pressure $P_{\rm Therm}$ (bottom left), and the radiation-to-warm gas pressure ratio $P_{\rm Therm} / P_{\rm Rad}^{\rm Direct}$ (bottom right), using $n_{\rm e, \, [SII]}$ (filled red contours) and $n_{\rm e, \, Str\ddot{o}m}$ (unfilled crimson contours); the dashed black line marks $P_{\rm Therm} = P_{\rm Rad}^{\rm Direct}$.
Radiation pressures in NGC~3256 are $2{-}3$ dex higher than similarly-sized clusters in nearby spirals. $P_{\rm Pad}^{\rm Direct}$ is the dominant feedback term in NGC~3256, while $P_{\rm Therm}$ dominates in normal galaxies.  
}
\label{fig:ngc3256-vs-phangs-pressures}
\end{figure*}

\begin{figure*}[ht]
\centering
\includegraphics[width=1\textwidth]{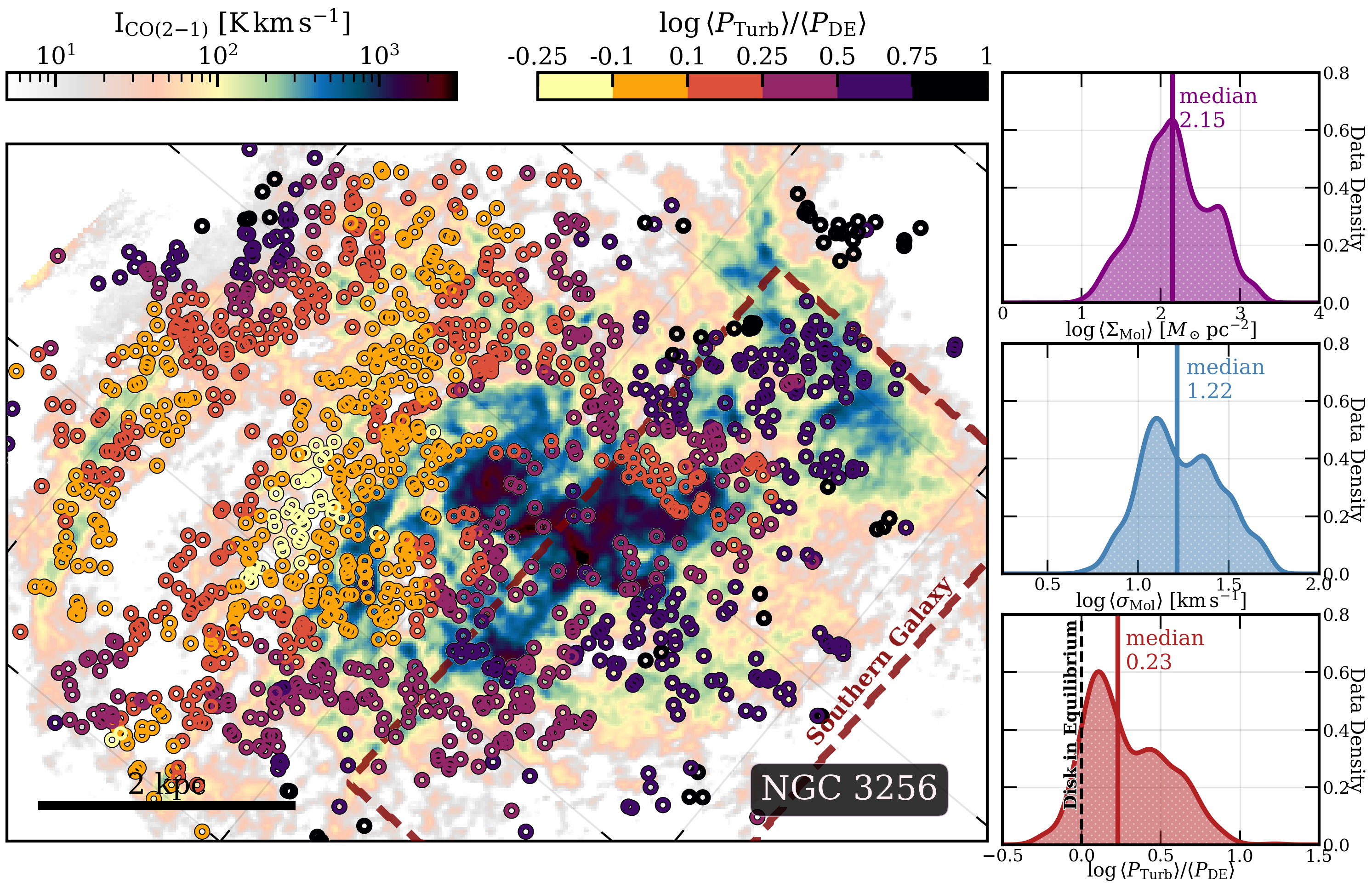} \\
\includegraphics[width=1\textwidth]{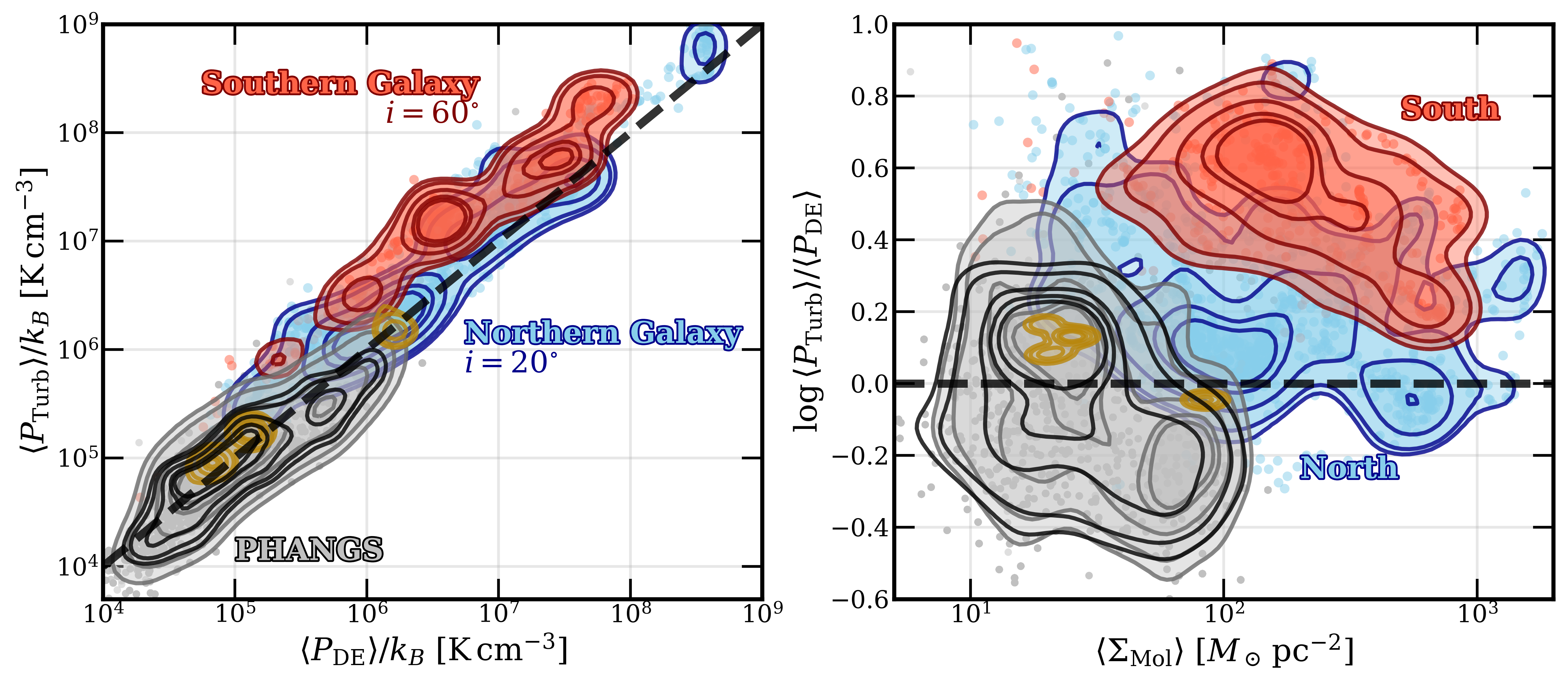}
\caption{
\textbf{Top left}: ALMA CO(2--1) integrated intensity map of NGC~3256, with young clusters colored by the ISM turbulent gas-to-disk equilibrium pressure $\log(\langle P_{\rm Turb}\rangle/\langle P_{\rm DE}\rangle)$. The dashed rectangle marks the southern galaxy. \textbf{Top right}: Normalized distributions of the inclination-corrected molecular-gas surface density $\langle \Sigma_{\rm Mol} \rangle$, CO velocity dispersion $\langle \sigma_{\rm Mol} \rangle$, and $\langle P_{\rm Turb}\rangle/\langle P_{\rm DE}\rangle$. Solid vertical lines mark the medians (printed), and the black dashed line marks ISM disk pressure equilibrium. \textbf{Bottom left}: Comparing $\langle P_{\rm Turb} \rangle$ as a function of $\langle P_{\rm DE} \rangle$ for NGC~3256, clusters split by location -- the Northern (blue) and Southern galaxy (red); and around all \ion{H}{2} regions in PHANGS \edit{star forming} galaxies \citep[grey;][]{Sun2020, Sun2022, Pathak2025b}, subset of PHANGS \ion{H}{2} regions in galaxy centers (yellow), and with similar sizes ($R\leq15$ pc; black contours). \textbf{Bottom right}: $\langle P_{\rm Turb}\rangle/\langle P_{\rm DE}\rangle$ as a function of $\langle \Sigma_{\rm Mol} \rangle$. The dashed black lines mark equilibrium, $\langle P_{\rm Turb} \rangle = \langle P_{\rm DE} \rangle$.
Both ISM pressures in NGC~3256 are $\sim1{-}3$ dex higher than PHANGS galaxies. $\sim30\%$ clusters are found in turbulence-dominated ISM, most of which correspond to the overlap region and the southern nucleus.
}
\label{fig:external-ism-pressures}
\end{figure*}

\begin{figure*}[ht]
\centering
\includegraphics[width=1\textwidth]{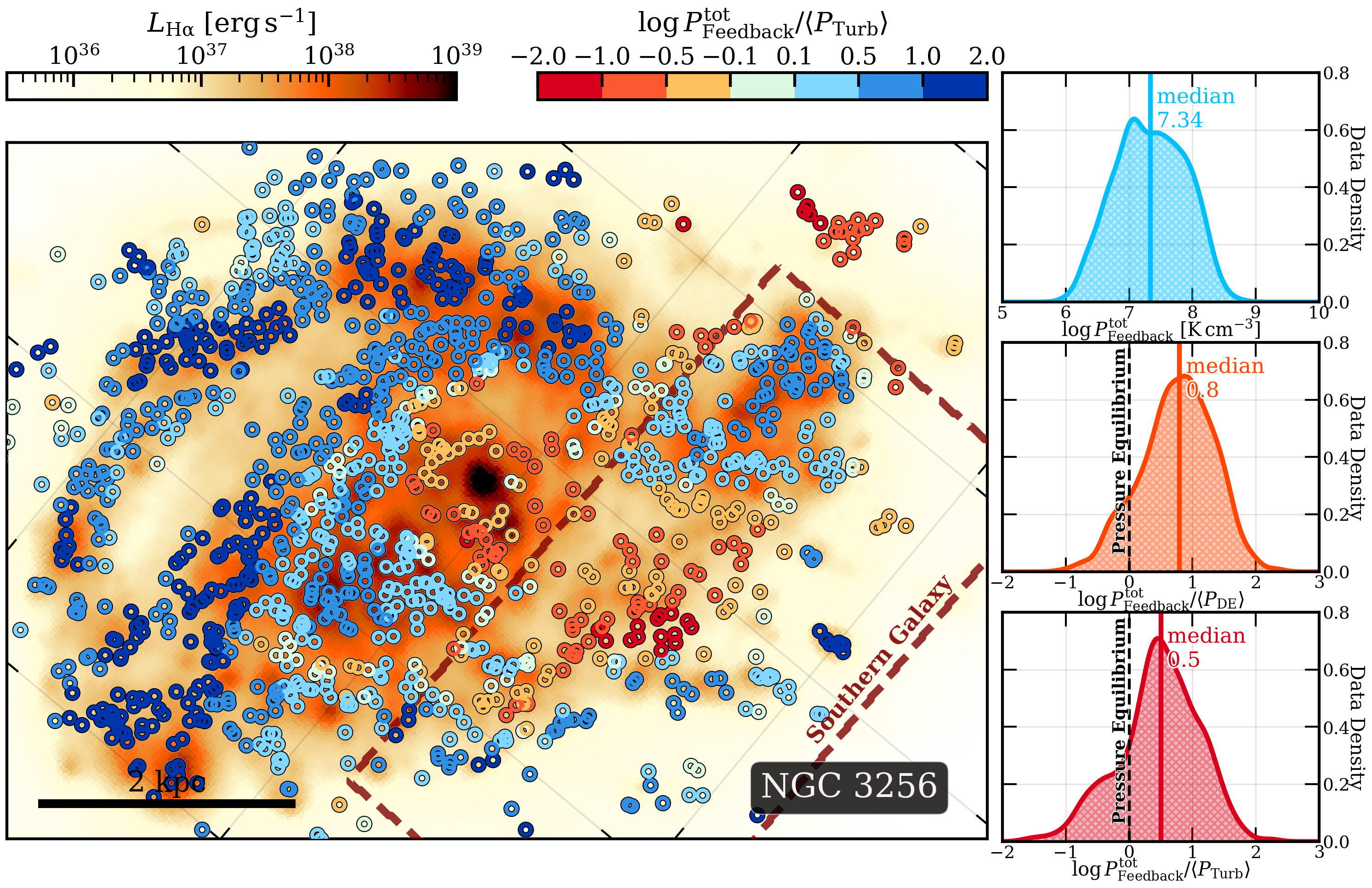} \\
\vspace{-1.00mm} 
\includegraphics[width=1\textwidth]{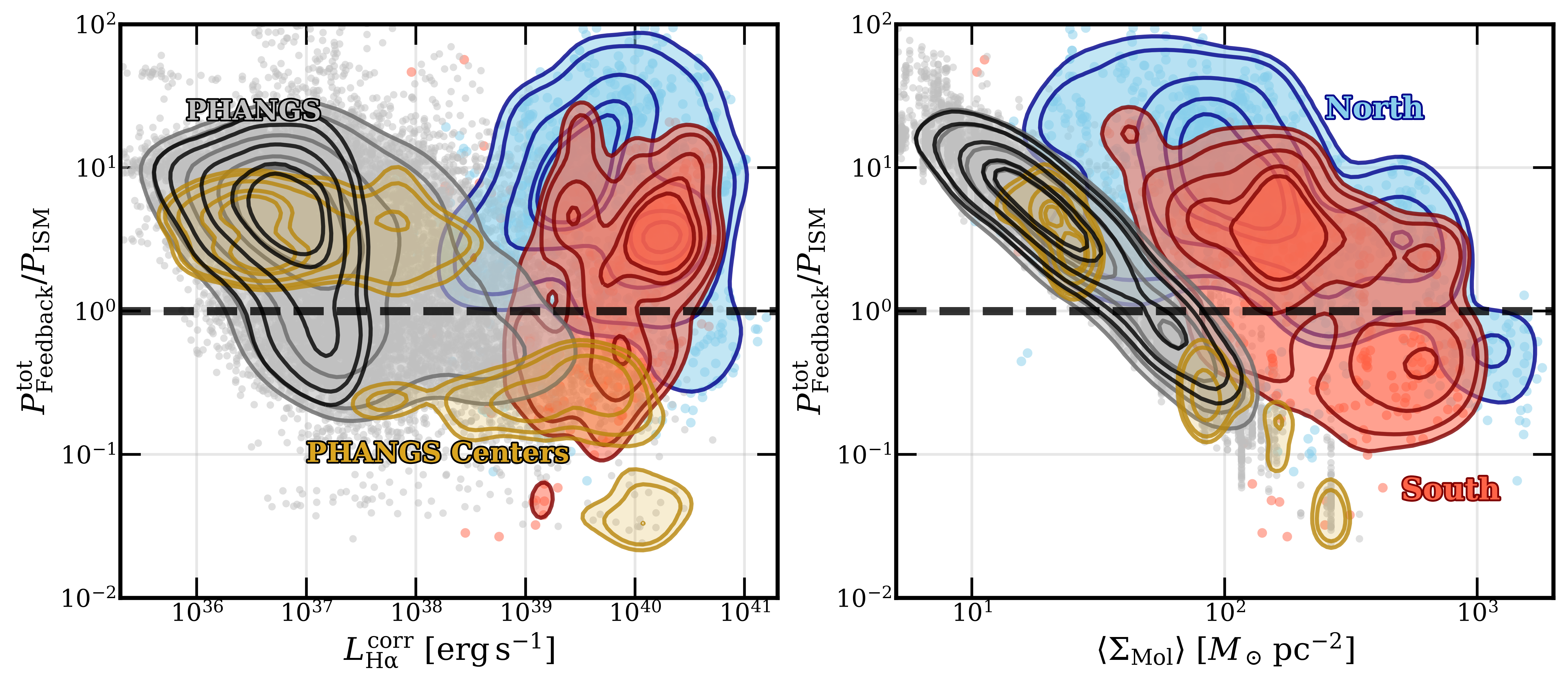} 
\caption{
\textbf{Top left}: MUSE H$\alpha$ emission map, with clusters colored by the pre-supernova stellar feedback ``overpressure'' $P_{\rm Feedback}^{\rm tot}/\langle P_{\rm Turb}\rangle$. Maroon dashed region indicates the southern galaxy. \textbf{Top right}: Normalized distributions of the total pre-supernova feedback pressure $P_{\rm Feedback}^{\rm tot}$, $P_{\rm Feedback}^{\rm tot}/\langle P_{\rm DE} \rangle$, and $P_{\rm Feedback}^{\rm tot}/\langle P_{\rm Turb} \rangle$. Solid vertical lines mark the medians (printed), and dashed black lines mark pressure equilibrium. \textbf{Bottom}: Feedback-to-ambient pressure ratio, $P_{\rm Feedback}^{\rm tot}/\langle P_{\rm Turb} \rangle$ for NGC~3256 and $P_{\rm Feedback}^{\rm tot}/\langle P_{\rm DE} \rangle$ for PHANGS, as a function of extinction-corrected cluster H$\alpha$ luminosity (left) and molecular-gas surface density (right). Gray points show the full PHANGS sample, black contours show $R\leq15$ pc \ion{H}{2} regions, gold contours show PHANGS galaxy centers, and blue and red contours show the northern and southern galaxy in the merger, respectively. The dashed black lines mark pressure equilibrium between stellar feedback and the turbulent ISM.
Despite having both higher feedback pressures and ISM pressures, similar sized clusters in NGC~3256 and PHANGS are similarly over-pressured.
}
\label{fig:feedback-pressure-balance}
\end{figure*}

\subsection{Radiation Pressure is the Dominant Pre-Supernova Feedback Term} \label{sec:results:dom-feedback-term}

On cluster scales in NGC~3256, 
radiation pressures dominate the total (summed) pre-supernova feedback budget, with $P_{\rm Rad}^{\rm Direct}$  
accounting for $\sim40\%$ of $P_{\rm Feedback}^{\rm tot}$, and 
the total radiation pressure, $P_{\rm Rad} = P_{\rm Rad}^{\rm Direct} + P_{\rm Rad}^{\rm Reprocessed} + P_{\rm Rad}^{\rm Ion}$, accounts for $\approx60\%$ of 
$P_{\rm Feedback}^{\rm tot}$
(Fig.~\ref{fig:ngc3256-intro-all-pressures}, Table \ref{tab:summary-all}).
Despite the fact that our radiation pressure estimates may be biased low, all three radiation pressures in NGC~3256 are $\sim2$ dex higher than in nearby spiral galaxies \citep[$\sim 18000$ \ion{H}{2} regions from PHANGS;][]{Pathak2025a} and the Magellanic Clouds \citep[][Fig.~\ref{fig:ngc3256-vs-phangs-pressures}]{Lopez2014}. This is true even when comparing similarly-sized \edit{star forming} regions in PHANGS ($\leq 15$ pc) and NGC~3256 (10 pc). In NGC~3256, the Balmer decrement $A_{\rm V}$ is $\sim 2{-}3 \times$ higher then in PHANGS, and clusters in NGC~3256 have higher H$\alpha$ and higher mid-IR luminosities (even after local background subtraction, see \S\ref{sec:cluster-sample}), both of which contribute to the 2 dex difference in radiation pressures.

The dominant pre-supernova feedback mechanism thus changes from $P_{\rm Therm}$ in normal \edit{star forming} regions in the Magellanic Clouds and PHANGS \citep[][]{Lopez2014, Barnes2022, Pathak2025a} to radiation pressure in the LIRG, where $P_{\rm Therm}$ is only $0.1{-}0.5$ dex higher (Fig.~\ref{fig:ngc3256-vs-phangs-pressures}) than in PHANGS.\footnote{Note that while $P_{\rm Rad}^{\rm Direct} \propto L_{\rm H\alpha}^{\rm corr}$, Str\"omgren $P_{\rm Therm} \propto \sqrt{L_{\rm H\alpha}^{\rm corr}}$.}
\edit{The $P_{\rm Therm} / P_{\rm Rad}^{\rm Direct}$ we observe in NGC~3256 is more similar to previous measurements in
\edit{sub-parsec sized} ultra-compact \ion{H}{2} regions \citep[UCHRs, see][]{Olivier2021} and \edit{roughly 1 parsec sized} compact \ion{H}{2} regions in the Milky Way central molecular zone \citep[CMZ,][]{Barnes2020}. These present high-pressure local environments similar to those more common in NGC~3256, but are at scales that are difficult to resolve in Local galaxies \citep[$D<5$ Mpc, e.g., $\sim0.5$ pc-sized Super Star Clusters in the center of NGC~253;][]{2021LEVY}, and impossible to observe in PHANGS ($D\approx 8{-}20$ Mpc) and GOALS targets ($D\gtrsim30$ Mpc).}

\subsection{Higher Radiation Trapping Factor} \label{sec:results:high-ftrap}

In addition to $P_{\rm Rad}^{\rm Direct} > P_{\rm Therm}$, the momentum contribution from IR photons is not negligible in NGC~3256. The median radiation trapping factor is $f_{\rm trap}=P_{\rm Rad}^{\rm Reprocessed}/P_{\rm Rad}^{\rm Direct}\approx0.2 {-} 0.6$ (Fig.~\ref{fig:ngc3256-vs-phangs-pressures}), with systematic spatial variation, increasing in the more dusty Southern galaxy (see Fig.~\ref{fig:ngc3256-intro-all-pressures}). 

The median $f_{\rm trap}$ in NGC~3256 is $\sim3{-}5\times$ higher than previous $f_{\rm trap}$ measurements in nearby `normal' \edit{star forming} galaxies and the Magellanic Clouds, where both the dust column density and IR luminosities are significantly lower, and \edit{star formation} is less clumpy \citep[][]{Pathak2025a}. 
As in Fig.~\ref{fig:ngc3256-vs-phangs-pressures}, only a small fraction of PHANGS regions ($\sim25\%$) show similar $f_{\rm trap}>0.1$ as NGC~3256, and only $<10\%$ of clusters in NGC~3256 show $f_{\rm trap} <0.1$.  
On the other end, only $\sim5\%$ of our clusters show $f_{\rm trap} \geq 1$, where the momentum contribution from IR photons (in the single scattering limit) exceeds the direct radiation pressure from UV photons. Most $f_{\rm trap} \geq 1$ clusters lie close to the highly obscured nucleus of the southern galaxy, where the true attenuation is likely much higher than the Balmer decrement, and we are more likely to under-estimate $L_{\rm H\alpha}^{\rm corr}$. 

\subsection{Typical Ionized Gas Pressures and Electron Number Densities}

In contrast with other pressure terms, the ionized gas pressure $P_{\rm Therm}$ shows a narrower range in values across our sample, with only $\sim1$ dex scatter. Our [SII] estimates yield median $n_{\rm e, [SII]} \approx 100 {-} 200 \rm\,cm^{-3}$ (see Table \ref{tab:summary-all}), with $<15\%$ variation due to realistic changes in the assumed $T_{\rm e}$, $A_{\rm V}$, and details of background subtraction. While we use the MUSE [SII]-derived $n_{\rm e, [SII]}$ and resulting $P_{\rm Therm}$ as our fiducial estimate, the Str\"omgren estimate yields $0.2{-}0.3$ dex higher pressures. Neither estimate yields $P_{\rm Therm} > P_{\rm Rad}^{\rm Direct}$.

This is in stark contrast with \edit{star forming} regions in the Magellanic Clouds and PHANGS, where typically $P_{\rm Therm} \gg P_{\rm Rad}^{\rm Direct}$ (Fig.~\ref{fig:ngc3256-vs-phangs-pressures}). Clusters in NGC~3256 show only $0.1{-}0.5$ dex higher $P_{\rm Therm}$ but $\sim100\times$ higher radiation pressures at matched physical sizes ($\sim 10{-}15$ pc).  
On average, to reach $P_{\rm Therm} \approx P_{\rm Rad}^{\rm Direct}$ in NGC~3256 would require $\gtrsim5\times$ higher $n_{\rm e}$.

\subsection{High Ambient ISM Pressures}

The ISM in NGC~3256 shows $\approx1{-}3$ dex higher $\langle P_{\rm Turb} \rangle$ and $\langle P_{\rm DE} \rangle$ compared to PHANGS galaxies \citep[Fig.~\ref{fig:external-ism-pressures};][]{Sun2020, Sun2022}. This is consistent with \citet[][]{Brunetti2021}, modulo our inclination correction. 

For a disk in hydrostatic equilibrium, we expect on average $\langle P_{\rm Turb} \rangle \approx \langle P_{\rm DE} \rangle$ \citep[][]{Ostriker2022}.\footnote{This assumes that $P_{\rm Turb}$ captures a volume-filling equilibrium phase, not clumpy, self-gravitating structures. In addition, it is possible we are under-estimating $\rho_*$ and hence $P_{\rm DE}$, since $M_*/L$ is uncertain.} %, and both terms can be used interchangeably to estimate the ambient ISM pressure.
While this is true in most parts of the Northern galaxy, the Southern galaxy shows median $\log (\langle P_{\rm Turb} \rangle / \langle P_{\rm DE} \rangle ) \approx 0.5$. 
This may imply that the molecular gas is highly turbulent and likely not confined to a disk in vertical equilibrium across much of the merger, where both $\Sigma_{\rm Mol}$ and $\sigma_{\rm Mol}$ are high.\footnote{Note that while $\langle P_{\rm Turb} \rangle / \langle P_{\rm DE} \rangle$ is independent of inclination effects since the factor of $\cos^2 i$ cancels out, $\sigma_{\rm Mol}$ can still be an overestimate due to projection effects if the $\rm CO(2{-}1)$ line profile is not a single Gaussian. Indeed in the interaction zone close to the southern galaxy, the $\rm CO(2{-}1)$ equivalent width (EW) can be up to 30\% lower than $\sigma_{\rm Mol}$.}  
This is consistent with the Southern galaxy being likely disturbed with merger-driven turbulence, \edit{as evidenced by both  $\langle \Sigma_{\rm Mol} \rangle$ and $\langle \sigma_{\rm Mol} \rangle$ even after inclination correction (Fig.~\ref{fig:external-ism-pressures}),} compared to the relatively unperturbed Northern disk.
\edit{In addition, if the linewidth is primarily caused by hierarchical infall rather than random motions of cold gas in a turbulent medium, the apparent $\langle P_{\rm Turb} \rangle$ can greatly exceed the apparent $\langle P_{\rm DE} \rangle$ \citep[e.g.,][and references therein]{2026VASQUEZ-SEMADENI}.}
Since on average $\langle P_{\rm Turb} \rangle \gtrsim \langle P_{\rm DE} \rangle$, we use $P_{\rm In} = \langle P_{\rm Turb} \rangle$ as the effective confining ISM pressure against which we compare the strength of cluster-scale pre-supernova stellar feedback \S\ref{sec:result:over-pressured-clusters}.

\subsection{Over-Pressured Clusters} \label{sec:result:over-pressured-clusters}

In Fig.~\ref{fig:feedback-pressure-balance}, we compare the total pre-supernova stellar feedback pressure $P_{\rm Feedback}^{\rm tot}$ against the local confining ISM pressure $\langle P_{\rm Turb} \rangle$ as the log-``overpressure'' $\log P_{\rm Feedback}^{\rm tot} / \langle P_{\rm Turb} \rangle$. 
Despite the high ambient ISM pressure, most clusters are overpressured ($P_{\rm Feedback}^{\rm tot} > \langle P_{\rm Turb} \rangle$) and can in principle expand into their surroundings before the onset of supernovae.
While clusters are overpressured across most of the FoV, clusters appear locally pressure-confined in only the densest and most turbulent parts of the ISM. This includes regions close to the two nuclei and in the interacting zone between the two galaxies.

Comparing between PHANGS \citep[as in][]{Pathak2025b} and NGC~3256, it appears that the majority of clusters in both NGC~3256 ($R=10$ pc) and similarly sized PHANGS \ion{H}{2} regions ($R\leq15$ pc regions in black contours) are similarly overpressured, $P_{\rm Feedback}^{\rm tot} / P_{\rm In} \approx 2{-}5$.
While the strength of stellar feedback is set by the properties of the cluster, its effectiveness is set by the over-pressure relative to local conditions. 
Indeed, the over-pressure shows a stronger dependence on the local ISM density $\langle \Sigma_{\rm Mol} \rangle$ than the cluster luminosity $L_{\rm H\alpha}^{\rm corr}$ in NGC~3256 \citep[Fig.~\ref{fig:feedback-pressure-balance}, in agreement with][]{Barnes2021,McLeod2021,Pathak2025b}. 
The similar over-pressure observed in similarly-sized ($R\approx10\rm\,pc$) clusters in both NGC~3256 and PHANGS
means that a rise in ambient ISM pressure is often offset by a comparable increase in feedback (particularly, how much radiation is trapped by dust).

\section{Discussion} \label{sec:discussion}

Our cluster-scale measurements have direct implications for the impact of pre-supernova feedback in dense, dusty starbursts.
We provide first-order estimates of the timescale for nebular regions to stall (only relevant for over-pressured clusters) implied by our measurements (Table \ref{tab:summary-all}). 
We numerically integrate the momentum equation of a thin spherical shell until $v(t_{\rm stall}) \approx 0$. Assuming a shell of swept-up mass $m$, momentum $p_{\rm shell} = mv$, size $R$, moving into a uniform density ISM $\rho_{\rm ISM} = \langle \rho_{\rm Mol} \rangle = \langle \Sigma_{\rm Mol} \rangle / h_{\rm Mol}$ (fiducial $h_{\rm Mol} = 50$ pc),
\begin{equation}
    \begin{split}
        \dfrac{d p_{\rm shell}}{dt} = (P_{\rm Feedback}^{\rm tot} - P_{\rm ISM} - P_{\rm Grav}) 4 \pi R^2. % ,\\
        % m\dfrac{dv}{dt} &= (P_{\rm Feedback}^{\rm tot} - P_{\rm ISM} - P_{\rm Grav}) 4 \pi R^2 - v\dfrac{dm}{dt}.
    \end{split} \label{eq:shell-mom-eq}
\end{equation}
Assuming swept-up mass $\dfrac{dm}{dt} = 4\pi R^2 \rho_{\rm ISM} v$,
\begin{equation}
    \begin{split}
         \dfrac{dv}{dt} = \dfrac{4 \pi R^2}{m} \bigl (P_{\rm Feedback}^{\rm tot} - P_{\rm ISM} - P_{\rm Grav} - \rho_{\rm ISM} v^2 \bigr ). 
    \end{split} \label{eq:shell-mom-eq-in-use}
\end{equation}
For each cluster, we set $P_{\rm Feedback}^{\rm tot}$ at $t=0$ to our measurements (Eq.~\ref{eq:pfeedback-total-main}), and vary each term with $R (t)$ as $P_{\rm Rad} \propto R^{-2}$, $P_{\rm Wind} \propto R^{-2}$ \citep[neglecting the hot gas from wind-shell interaction since empirical constraints are not possible,][]{Teh2026}, and $P_{\rm Therm} \propto R^{-3/2}$. We set the initial shell mass $m_0$ following \citet[][]{Pathak2025b}\footnote{$m_0 = 0.5 M_{\rm Mol} = 0.5 \times 1.36 \, \langle \Sigma_{\rm Mol} \rangle \, \pi R^2$},
$M_{\rm Enclosed} = M_{\rm cluster} + M_{\rm HII}$ \citep[following the method in][but ignoring the mass of old stars on $\sim10$ pc-scales]{Pathak2025b, Blackstone2023}, and evolving shell mass $m(t) = m_0 + \frac{4}{3} \rho_{\rm ISM} \pi R^3(t)$, which yields\footnote{Note that our first-order estimate does not vary cluster luminosity and feedback output, $M_{\rm Enclosed}$, local ISM density, and optical depth.}
\begin{equation}
    \begin{split}
        P_{\rm Grav}(t) = \dfrac{Gm(t)}{4\pi R^4(t)} \bigl ( M_{\rm Enclosed} + \frac{1}{2} m(t) \bigr ).
    \end{split}
\end{equation}

Our first-order estimate yields $t_{\rm stall}\approx1.5{-}2\rm\,Myr$ in NGC~3256, much shorter than pre-supernova feedback timescales (see Table~\ref{tab:summary-all}), and $t_{\rm stall}\approx4\rm\,Myr$ for $R\approx10\rm\,pc$ PHANGS \ion{H}{2} regions. 
\edit{Because of similar overpressure between NGC~3256 and PHANGS \ion{H}{2} regions, the stall radius $R_{\rm stall}$ is similar between} clusters in NGC~3256, $R_{\rm stall} \approx 22\rm\,pc$ and PHANGS, $R_{\rm stall} \approx 20\rm\,pc$ \edit{(Table~\ref{tab:summary-all})}. Hence, regions of similar over-pressure show similar $R_{\rm stall}\approx 2\times R(t=0)$, despite the difference in environment and details of feedback.

Pre-supernova feedback is important in both normal and extreme \edit{star forming} environments. 
However, higher ISM densities in NGC~3256 \edit{increase} $P_{\rm Grav}$ and the ``drag'' term $\rho_{\rm ISM} v^2$ faster than in \edit{galaxies in} PHANGS, resulting in shorter $t_{\rm stall}$ \edit{than is typically seen in less luminous star forming galaxies.}
Follow-up work will include more sophisticated numerical modeling of the momentum output and coupling between stellar feedback and the local ISM, informed by our measurements of cluster and ISM properties \citep[following][]{Teh2026, Appel2026}.

We provide the template for the necessary follow-up work to extend cluster-scale feedback and pressure-balance studies to more distant LIRG and ULIRG environments. Checking whether the key differences between NGC~3256 and normal \edit{star forming} environments hold across a wider range of starburst environments is crucial to test how stellar feedback regulates \edit{star formation} and whether the momentum deposited from small-scale feedback matters for driving larger-scale outflows \citep[][]{Thompson2005, Murray2010}. 
Finally, our measurements should be interpreted as lower limits on cluster-scale feedback pressures, \edit{due to our conservative choice of $R=10$ pc, momentum-conserving wind assumption where $\alpha_P=1$, and conservative choice of $A_{\rm V}$ from the MUSE Balmer decrement (\S\ref{sec:measuring-pre-supernova-feedback-pressures}).} The true cluster-scale over-pressure due to pre-supernova feedback may thus be higher. 
Spectroscopic follow-up \edit{(L. Lenkic et al. in prep.)} will provide better constraints on cluster-scale ionized gas luminosities and $A_{\rm V}$ using near-IR H-recombination lines \edit{in GOALS galaxies}.

\section{Summary} \label{sec:summary}

\begin{deluxetable*}{lcrrrrrr}[th!]
\tabletypesize{\small}
\tablecaption{Summary of cluster properties \label{tab:summary-all}}
\tablewidth{1\textwidth}
\tablehead{
\multicolumn{2}{c}{\textsc{Quantity}} & \multicolumn{3}{c}{\textsc{Unweighted}} & \multicolumn{3}{c}{\textsc{$L_{\rm H\alpha}^{\rm corr}$-weighted}} \\ 
\hline
  &  unit   & All  & N & S & All  & N & S
}
\startdata 
\multicolumn{8}{l}{ {\textsc{Cluster Properties}}  } \\ \hline %\\ [-8pt]
$L_{\rm H\alpha}$ & $\log \rm erg \, s^{-1}$ & $39.14_{38.49}^{39.74}$ & $39.19_{38.53}^{39.84}$ & $39.05_{38.41}^{39.49}$ & $39.75_{39.25}^{40.11}$ & $39.9\edit{0}_{39.38}^{40.16}$ & $39.39_{39.06}^{39.72}$ \\
$L_{\rm H\alpha}^{\rm corr}$ & $\log \rm erg \, s^{-1}$ & $39.77_{39.07}^{40.41}$ & $39.75_{39.05}^{40.44}$ & $39.85_{39.15}^{40.34}$ & $40.47_{40.0\edit{0}}^{40.8\edit{0}}$ & $40.53_{40.03}^{40.87}$ & $40.33_{39.93}^{40.58}$ \\
$n_{\rm e, SII}$ & $\log \rm cm^{-3}$ & $2.07_{1.8\edit{0}}^{2.37}$ & $2.07_{1.8\edit{0}}^{2.41}$ & $2.07_{1.8\edit{0}}^{2.27}$ & $2.36_{2.11}^{2.58}$ & $2.43_{2.15}^{2.61}$ & $2.22_{2.0\edit{0}}^{2.38}$ \\
$L_{\rm F560W}$ & $\log \rm erg \, s^{-1}$ & $40.56_{39.99}^{41.08}$ & $40.54_{39.98}^{41.12}$ & $40.61_{40.05}^{41.05}$ & $41.1\edit{0}_{40.6\edit{0}}^{41.49}$ & $41.19_{40.64}^{41.55}$ & $40.9\edit{0}_{40.47}^{41.2\edit{0}}$ \\
$L_{\rm F770W}$ & $\log \rm erg \, s^{-1}$ & $41.19_{40.57}^{41.7\edit{0}}$ & $41.17_{40.55}^{41.75}$ & $41.24_{40.62}^{41.65}$ & $41.68_{41.2\edit{0}}^{42.03}$ & $41.78_{41.24}^{42.12}$ & $41.51_{41.1\edit{0}}^{41.8\edit{0}}$ \\
$L_{\rm F1500W}$ & $\log \rm erg \, s^{-1}$ & $40.82_{40.18}^{41.5\edit{0}}$ & $40.78_{40.15}^{41.57}$ & $40.9\edit{0}_{40.25}^{41.36}$ & $41.48_{40.93}^{41.99}$ & $41.6\edit{0}_{40.93}^{42.04}$ & $41.23_{40.9\edit{0}}^{41.58}$ \\
[2pt]
\hline
\multicolumn{8}{l}{ {\textsc{Local ISM Properties}}  } \\ \hline
$A_{\rm V}$ & mag & $1.78_{1.31}^{2.57}$ & $1.6\edit{0}_{1.25}^{2.26}$ & $2.36_{1.85}^{2.95}$ & $2.01_{1.45}^{2.86}$ & $1.86_{1.37}^{2.66}$ & $2.63_{1.99}^{3.55}$ \\
$\langle \tau_{\rm UV} \rangle$ & ${-}$ & $3.72_{2.74}^{5.38}$ & $3.35_{2.62}^{4.74}$ & $4.95_{3.87}^{6.18}$ & $4.2\edit{0}_{3.04}^{6.0\edit{0}}$ & $3.89_{2.87}^{5.56}$ & $5.51_{4.17}^{7.43}$ \\
$ \tau_{\rm F1500W} $ & ${-}$ & $0.04_{0.03}^{0.06}$ & $0.04_{0.03}^{0.05}$ & $0.05_{0.04}^{0.07}$ & $0.05_{0.03}^{0.07}$ & $0.04_{0.03}^{0.06}$ & $0.06_{0.05}^{0.08}$ \\
$\langle \Sigma_{\rm Mol} \rangle$ & $\log M_{\odot} \, \rm pc^{-2}$ & $2.22_{1.79}^{2.81}$ & $2.12_{1.72}^{2.71}$ & $2.54_{2.2\edit{0}}^{3.04}$ & $2.69_{2.19}^{3.1\edit{0}}$ & $2.69_{2.13}^{3.09}$ & $2.72_{2.46}^{3.11}$ \\
$\langle \sigma_{\rm CO(2{-}1)} \rangle$ & $\log \rm km \, s^{-1}$ & $1.25_{1.04}^{1.58}$ & $1.16_{1.02}^{1.41}$ & $1.53_{1.36}^{1.67}$ & $1.42_{1.17}^{1.66}$ & $1.36_{1.14}^{1.65}$ & $1.56_{1.49}^{1.68}$ \\ [2pt]
\hline
\multicolumn{8}{l}{ {\textsc{Pre-Supernova Feedback Pressures}} (\S\ref{sec:measuring-pre-supernova-feedback-pressures}) } \\ \hline
$P_{\rm Rad}^{\rm Direct}$ & $\log \rm K \, cm^{-3}$ & $6.99_{6.31}^{7.65}$ & $6.97_{6.28}^{7.67}$ & $7.1\edit{0}_{6.4\edit{0}}^{7.59}$ & $7.7\edit{0}_{7.23}^{8.05}$ & $7.77_{7.25}^{8.12}$ & $7.57_{7.17}^{7.83}$ \\
$P_{\rm Rad}^{\rm Reprocessed}$ & $\log \rm K \, cm^{-3}$ & $6.44_{5.91}^{7.03}$ & $6.38_{5.89}^{7.02}$ & $6.52_{6.03}^{7.05}$ & $6.98_{6.52}^{7.39}$ & $7.05_{6.51}^{7.43}$ & $6.81_{6.52}^{7.31}$ \\
$P_{\rm Rad}^{\rm Ion}$ & $\log \rm K \, cm^{-3}$ & $6.39_{5.7\edit{0}}^{7.04}$ & $6.37_{5.68}^{7.07}$ & $6.48_{5.78}^{6.97}$ & $7.1\edit{0}_{6.63}^{7.43}$ & $7.16_{6.65}^{7.5\edit{0}}$ & $6.96_{6.56}^{7.21}$ \\
$P_{\rm Rad}$ & $\log \rm K \, cm^{-3}$ & $7.2\edit{0}_{6.57}^{7.82}$ & $7.16_{6.55}^{7.84}$ & $7.3\edit{0}_{6.71}^{7.79}$ & $7.89_{7.4\edit{0}}^{8.21}$ & $7.94_{7.41}^{8.27}$ & $7.76_{7.35}^{8.0\edit{0}}$ \\
$P_{\rm Wind}$ & $\log \rm K \, cm^{-3}$ & $7.07_{6.37}^{7.72}$ & $7.05_{6.36}^{7.74}$ & $7.15_{6.45}^{7.64}$ & $7.77_{7.3\edit{0}}^{8.1\edit{0}}$ & $7.83_{7.33}^{8.17}$ & $7.63_{7.24}^{7.89}$ \\
$P_{\rm Therm}$ & $\log \rm K \, cm^{-3}$ & $6.28_{6.0\edit{0}}^{6.57}$ & $6.28_{6.0\edit{0}}^{6.61}$ & $6.27_{6.0\edit{0}}^{6.47}$ & $6.56_{6.32}^{6.78}$ & $6.63_{6.36}^{6.81}$ & $6.42_{6.2\edit{0}}^{6.58}$ \\
$P_{\rm Feedback}^{\rm tot}$ & $\log \rm K \, cm^{-3}$ & $7.33_{6.75}^{7.94}$ & $7.3\edit{0}_{6.73}^{7.95}$ & $7.43_{6.88}^{7.9\edit{0}}$ & $8.0\edit{0}_{7.53}^{8.32}$ & $8.06_{7.55}^{8.38}$ & $7.88_{7.48}^{8.1\edit{0}}$ \\ [2pt]
\hline
\multicolumn{8}{l}{ {\textsc{ISM Pressures}} (\S\ref{sec:measuring-ism-pressures}) } \\ \hline
$\langle P_{\rm Turb} \rangle$ & $\log \rm K \, cm^{-3}$ & $6.85_{6.03}^{7.71}$ & $6.46_{5.98}^{7.58}$ & $7.26_{6.49}^{7.85}$ & $7.54_{6.63}^{8.45}$ & $7.55_{6.45}^{8.58}$ & $7.48_{7.09}^{7.83}$ \\
$\langle P_{\rm DE} \rangle$ & $\log \rm K \, cm^{-3}$ & $6.7\edit{0}_{5.86}^{7.74}$ & $6.41_{5.78}^{7.56}$ & $7.22_{6.55}^{8.18}$ & $7.56_{6.6\edit{0}}^{8.43}$ & $7.53_{6.41}^{8.59}$ & $7.75_{7.12}^{8.2\edit{0}}$ \\ [2pt]
\hline
\multicolumn{8}{l}{ {\textsc{Pressure Ratios and Timescales}}  } \\ \hline
$f_{\rm trap}$ & ${-}$ & $0.27_{0.15}^{0.62}$ & $0.27_{0.15}^{0.58}$ & $0.28_{0.14}^{0.73}$ & $0.2\edit{0}_{0.11}^{0.37}$ & $0.19_{0.11}^{0.34}$ & $0.21_{0.12}^{0.48}$ \\
$P_{\rm Therm} / P_{\rm Rad}^{\rm Direct}$ & ${-}$ & $0.18_{0.08}^{0.57}$ & $0.2\edit{0}_{0.08}^{0.6}$ & $0.15_{0.07}^{0.45}$ & $0.07_{0.04}^{0.15}$ & $0.07_{0.04}^{0.15}$ & $0.07_{0.05}^{0.14}$ \\
$P_{\rm Rad}^{\rm Direct} / P_{\rm Feedback}^{\rm tot}$ & ${-}$ & $0.34_{0.27}^{0.37}$ & $0.34_{0.28}^{0.37}$ & $0.35_{0.27}^{0.38}$ & $0.37_{0.34}^{0.39}$ & $0.37_{0.34}^{0.39}$ & $0.37_{0.34}^{0.39}$ \\
$P_{\rm Therm} / P_{\rm Feedback}^{\rm tot}$ & ${-}$ & $0.06_{0.03}^{0.16}$ & $0.07_{0.03}^{0.17}$ & $0.05_{0.02}^{0.12}$ & $0.03_{0.02}^{0.05}$ & $0.03_{0.02}^{0.05}$ & $0.03_{0.02}^{0.05}$ \\
$\langle P_{\rm Turb} \rangle / \langle P_{\rm DE} \rangle$ & ${-}$ & $1.13_{0.77}^{2.07}$ & $1.22_{0.91}^{2.38}$ & $0.83_{0.55}^{1.19}$ & $1.08_{0.76}^{1.83}$ & $1.2\edit{0}_{0.82}^{1.88}$ & $0.77_{0.44}^{1.09}$ \\
$P_{\rm Feedback}^{\rm tot} / \langle P_{\rm Turb} \rangle$ & ${-}$ & $4.37_{0.92}^{18.9}$ & $5.49_{1.43}^{22.21}$ & $2.53_{0.41}^{7.45}$ & $3.92_{0.78}^{16.81}$ & $4.51_{0.78}^{22.24}$ & $3.44_{0.81}^{8.84}$ \\
$t_{\rm stall}$ & Myr & $1.75_{0.25}^{3.85}$ & $2.18_{0.64}^{4.13}$ & $0.83_{0.07}^{1.33}$ & $1.22_{0.07}^{3.06}$ & $1.37_{0.06}^{3.4\edit{0}}$ & $0.77_{0.11}^{0.95}$ \\
$R_{\rm stall}$ & pc & $24.64_{10.13}^{47.32}$ & $26.84_{10.43}^{49.83}$ & $19.0\edit{0}_{10.03}^{33.49}$ & $22.01_{10.04}^{46.68}$ & $23.04_{10.03}^{50.94}$ & $18.97_{10.05}^{33.49}$ \\ [2pt]
\hline
\multicolumn{8}{l}{ \edit{\textsc{PHANGS Timescales}:}  } \vspace{-0.1in} \\  %\hline
                 &     & All  & $R\leq15$ pc & Centers & All  & $R\leq15$ pc & Centers \\\hline
$t_{\rm stall}$  & Myr & $4.39_{0.25}^{10.73}$   &  $4.66_{2.25}^{9.30}$    & $2.86_{0.10}^{5.82}$    & $0.25_{0.13}^{3.87}$      & $4.44_{0.24}^{10.37}$   &  $0.07_{0.06}^{0.15}$      \\
$R_{\rm stall}$  & pc  & $29.67_{14.98}^{67.54}$ &  $23.03_{13.03}^{44.50}$ & $32.53_{15.18}^{87.42}$ & $101.93_{57.35}^{167.75}$ & $23.84_{12.91}^{51.42}$ &  $138.41_{82.46}^{200.72}$ \\ [2pt]
\enddata
\tablecomments{
Summary of cluster properties and key measurements. The unweighted and $L_{\rm H\alpha}^{\rm corr}$-weighted median and ${16^{\rm th}}{-}{84^{\rm th}}$ percentile range (as median$_{16^{\rm th} \, \rm percentile}^{84^{\rm th} \, \rm percentile}$) for each quantity is presented for the full sample, clusters in the Northern, and Southern galaxy, respectively.
\edit{We include the stalling timescale and radius estimates for all PHANGS \ion{H}{2} regions, PHANGS regions with $R\leq15$ pc, and PHANGS \ion{H}{2} regions in galaxy centers, both unweighted and weighted by $L_{\rm H\alpha}^{\rm corr}$.}
}
\end{deluxetable*}

In this Letter, we present the first measurements of all major pre-supernova stellar feedback pressures as well as confining ISM pressures across a statistically large sample of $\sim 1300$ young, massive star clusters \citep[from][]{Linden2024} in the closest LIRG, NGC~3256. 
We use matched JWST, MUSE, ALMA, and HST data from the GOALS Collaboration to establish the importance of pre-supernova stellar feedback for driving the expansion of nebular regions against confining ISM pressures even in the dense, turbulent ISM of a LIRG. 
This Letter extends resolved feedback pressure-balance measurements from the Milky Way and nearby spiral galaxies into the starburst regime. 
Our cluster-scale measurements in NGC~3256 show key differences from `normal' \edit{star forming} environments in the Magellanic Clouds and spiral galaxies.

\begin{enumerate}

    \item Cluster-scale pre-supernova stellar feedback pressures and ISM pressures are roughly $1{-}3$ dex higher in NGC~3256 than in the Magellanic Clouds and nearby spiral galaxies (Fig.~\ref{fig:ngc3256-vs-phangs-pressures}).
    
    \item UV radiation pressure on dust \edit{$P_{\rm Rad}^{\rm Direct}/k_{\rm B} \approx 10^7 \rm \, K \, cm^{-3}$} is the dominant cluster-scale feedback mechanism in NGC~3256(with $\sim1.5$ dex scatter, Fig.~\ref{fig:ngc3256-intro-all-pressures}). In contrast with normal \edit{star forming} regions ($P_{\rm Therm} \approx 20\times P_{\rm Rad}^{\rm Direct}$), the ionized gas pressure is sub-dominant in NGC~3256 ($P_{\rm Therm} \approx 0.1{-}0.5 \times P_{\rm Rad}^{\rm Direct}$, Fig.~\ref{fig:ngc3256-vs-phangs-pressures}).

    \item The IR reprocessed radiation pressure becomes increasingly important, with median $f_{\rm trap} = P_{\rm Rad}^{\rm Reprocessed} / P_{\rm Rad}^{\rm Direct} \approx 20{-}60\%$ (Fig.~\ref{fig:ngc3256-intro-all-pressures}). Only $<10\%$ clusters show $f_{\rm trap}$ values similar to normal \edit{star forming} regions ($\approx 5{-}10\%$).

    \item The typical [SII] electron number density is $150{-}250 \rm \, cm^{-\edit{3}}$, and $P_{\rm Therm}/k_B \approx 3\times 10^6 \rm \, K \, cm^{-3}$, ($\sim 0.6$ dex scatter). The Stro\"mgren estimate yields $n_{\rm e} \approx 300 \rm \, cm^{-\edit{3}}$ and $P_{\rm Therm}/k_B \approx 5\times 10^6 \rm \, K \, cm^{-3}$, $\approx 0.5$ dex higher than normal \edit{star forming} regions (Fig.~\ref{fig:ngc3256-vs-phangs-pressures}).

    \item ISM pressures in NGC~3256 are $\sim 1{-}3$ dex higher than nearby spiral galaxies (Fig.~\ref{fig:external-ism-pressures}) 
    and the turbulent gas pressure $\langle P_{\rm Turb} \rangle$ reflects the confining ISM pressure around star clusters.
    
    \item Roughly $75\%$ of young, massive star clusters in NGC~3256 are over-pressured relative \edit{to} their surroundings, where pre-supernova stellar feedback is expected to drive expansion on $\sim1{-}2\rm\,Myr$ timescales, before we expect them to stall at $\sim20$ pc scales.
    
    \item In both NGC~3256 and nearby spirals, $\sim 10$ pc-scale clusters appear similarly over-pressured, with $P_{\rm Feedback}^{\rm tot} / P_{\rm In}\approx 2{-}5$.
\end{enumerate}

\begin{acknowledgments}
% Acknowledgments go here
% No Generative Artificial Intelligence (GAI) or Large Language Model (LLM) was used in the preparation of any part of this Letter.

\edit{We thank the anonymous referee for their constructive feedback.}
D.P. gratefully acknowledges support from an IPAC Visiting Graduate Student Fellowship and the NSF GRFP.
\edit{This material is based upon work supported by the National Science Foundation Graduate Research Fellowship Program under Grant No. DGE-2240614.}
\edit{This research was supported by NASA grant JWST-ERS-01328.}
\edit{S.T.L acknowledges support from HST-GO-16914.021-A and HST-GO-18095.019-A.}
A.K.L. and D.P. gratefully acknowledge support from NSF AST AWD 2205628, JWST-GO-02107.009-A, and JWST-GO-03707.001-A. 
% A.K.L. also gratefully acknowledges 
\edit{V.U gratefully acknowledges partial funding support from NSF Astronomy and Astrophysics Research Grant 2536603, NASA ADSPS grant 80NSSC25K0169, as well as STScI grant JWST-GO-08391.001-A.}
C.R. acknowledges support from SNSF Consolidator grant F01$-$13252 and ANID BASAL project FB210003. 
\edit{K.M.S. acknowledges funding from JWST-GO-3707.005-A.}
\edit{J.N.S acknowledges support provided by the NSF through the Grote Reber Fellowship Program administered by Associated Universities, Inc./National Radio Astronomy Observatory.}

\edit{This work is based on observations made with the NASA/ ESA/CSA JWST.}
\edit{The JWST data presented in this Letter were obtained from
the Mikulski Archive for Space Telescopes (MAST) at the Space
Telescope Science Institute. The specific observations analyzed
can be accessed via doi:10.17909/7wqw-2r55.}
\edit{This research has made use of the NASA/IPAC Extragalactic Database (NED), which is operated by the Jet Propulsion Laboratory, California Institute of Technology, under contract with the National Aeronautics and Space Administration. Finally, the National Radio Astronomy Observatory is a facility of the National Science Foundation operated under cooperative agreement by Associated Universities, Inc.}
\edit{This research has also made use of the NASA/IPAC Infrared Science Archive, which is funded by the National Aeronautics and Space Administration and operated by the California Institute of Technology.}

\end{acknowledgments}

% % \begin{contribution}
% %%This section gives authors the space to recognize author contributions. The text inside this environment is NOT counted towards the total word quanta. At a minimum, manuscripts are expected to include this text:
% % All authors contributed equally to the Terra Mater collaboration.
% % \end{contribution}

\facilities{JWST, \edit{VLT:Yepun}, ALMA, HST, \edit{NED}, \edit{IRSA}}

\software{astropy \citep{2013A&A...558A..33A,2018AJ....156..123A,2022ApJ...935..167A}}

% \appendix

% \input{temp}

% \section{MIRI-to-Total IR Radiation Pressure}

\bibliography{main}{}
\bibliographystyle{aasjournalv7}

\end{document}